\documentclass[11pt,letterpaper]{article}
\usepackage[letterpaper,margin=1in]{geometry}
\usepackage{amsmath,amssymb,amsthm,mathtools,booktabs}
\usepackage{tikz}
\usetikzlibrary{arrows.meta}
\usepackage[hidelinks]{hyperref}
\newtheorem{theorem}{Theorem}[section]
\newtheorem{lemma}[theorem]{Lemma}
\newtheorem{corollary}[theorem]{Corollary}

\newcommand{\R}{\mathbb R}
\newcommand{\Z}{\mathbb Z}
\newcommand{\E}{\mathbb E}
\newcommand{\A}{\mathcal A}
\newcommand{\SP}{\operatorname{SP}}

\newcommand{\cone}{\operatorname{cone}}
\newcommand{\dd}{\mathrm d}
\newcommand{\norm}[1]{\lVert #1\rVert}
\newcommand{\doi}[1]{\href{https://doi.org/#1}{doi:\nolinkurl{#1}}}
\title{How Many Bits Do Shortest Paths Require?\\
\large Integer weights, real aspect ratios and planar boundary sources}
\author{Peiyuan Lin}
\hypersetup{pdftitle={How Many Bits Do Shortest Paths Require? Integer weights, real aspect ratios and planar boundary sources},pdfauthor={Peiyuan Lin}}
\date{}
\begin{document}
\maketitle
\begin{abstract}
How large must the positive integer edge weights of a directed network be to preserve a prescribed family of shortest paths? We show that even on an $n$-vertex directed acyclic graph in which every reachable pair has a unique shortest path, preserving all shortest paths can require positive integer edge weights as large as $2^{\Omega(n^2)}$, matching the classical Cramer upper bound up to constants in the exponent. When observations originate from at most $p$ roots, the tight worst-case bit-width jumps sharply from $\Theta(\log n)$ at $p \le 2$ to $\Theta(pn)$ for $3 \le p \le n$; under tie-allowing semantics, a single directed two-cycle already suffices to force the same $\Theta(pn)$ bound. Moreover, even if an algorithm is allowed to discard all but an arbitrary fixed positive fraction $\delta > 0$ of distinct-OD unit-weight requests, the required bit-width remains $n^{2-o(1)}$.

In contrast, topological restrictions dramatically reduce bit complexity. On planar digraphs of fixed treewidth, every realizable profile admits $O(n)$-bit weights (and $O(n\log n)$ bits on unrestricted planar digraphs). Furthermore, on planar DAGs whose sources and sinks lie on two disjoint boundary arcs---a class of unbounded treewidth---the entire all-sources shortest-path profile can be preserved with peak weight at most the number of arcs ($\Theta(\log n)$ bits); a flow decomposition of adjacent Monge distance differences yields explicit $\{0,1\}$ generators for both the corresponding real comparison cone and its integer semigroup modulo vertex potentials.
\end{abstract}

\section{Which shortest paths must survive?}\label{sec:intro}
Suppose an integer routing table assigns every arc a positive cost.
How large must its largest entry be if certain routes have to remain
shortest? Even on a graph in which every competing route has exactly
two arcs, a small real perturbation can hide a large integer cost.
Our lower bound realizes a sequence of quadratically many forced
doublings using only linearly many vertices.

Let $G=(V,E)$ be a simple directed graph with $n$ vertices and $m$ arcs.
Opposite arcs are allowed. We ignore orientation and identify opposite
arcs for planarity and treewidth. Write $\SP_w(s,t)$ for the set of
shortest paths and $w(P)$ for a path's cost. A request specifies a
nonempty simple path $P$ from a \emph{root} $s$ to $t$. A weak request
requires $P\in\SP_w(s,t)$. A strict request requires
$\SP_w(s,t)=\{P\}$. Roots need not have indegree zero. We reserve
\emph{source} and \emph{sink} for vertices of indegree and outdegree
zero, respectively. A \emph{profile} lists all shortest paths from a
specified root set to every reachable vertex, including all ties.

For a family $H$ of requests realizable by positive real weights, let
\[
 b(H)=\min_{w\in\Z_{>0}^{E}\ \mathrm{realizing}\ H}
       \big\lceil\log_2(1+\max_e w_e)\big\rceil,\qquad
 \Phi(H)=\inf_{w\in\R_{>0}^{E}\ \mathrm{realizing}\ H}
          \frac{\max_e w_e}{\min_e w_e}.
\]
For an edgeless graph use $0,1$ respectively. Logs are binary unless
written $\ln$. We take worst cases over families with at most $p$
distinct roots. The bit results also hold for attaining the maximum
sum of positive scores of satisfied requests in an arbitrary instance.
Indeed, apply an upper bound to any optimal satisfied subfamily.
For the converse, give each request of a feasible family unit score.

\paragraph{Earlier models.}
Bodwin~\cite{Bodwin} studies which path systems admit unique shortest
paths. Bernstein, Bodwin and Wein~\cite{BBW} study reweighting a given
graph with costs $w$ to costs $w'$ under
$\SP_{w'}(s,t)\subseteq\SP_w(s,t)$ for every pair.
They obtain a linear real aspect ratio on DAGs and exponential lower
bounds in general. Wang and Wein~\cite[Definitions 1.2 and 1.4,
Theorem 1.5]{WW} give a $2^{\Omega(n)}$ lower bound on integer peak
weight even on three layers with three middle vertices. They also
study a unit gap and approximate paths. Their inclusion permits old
ties to disappear and forbids new winners. Weak requests instead impose
$H_{st}\subseteq\SP_{w'}(s,t)$ for the listed paths. Strict requests
can leave other endpoint pairs unspecified. For an input with a unique
winner at every reachable pair the all-pairs inclusion forces exactly
these winners. This is where our quadratic exponent applies directly.
Our middle layer can grow with $n$, and our result concerns exact paths.

\begin{theorem}[Root threshold]\label{thm:root}
For sufficiently large $n$, uniformly over $1\le p\le n$, both weak and
strict requests have worst-case bit length $\Theta(\log n)$ for $p\le2$
and $\Theta(pn)$ for $p\ge3$. The second lower bound holds with two-arc
requests on a three-layer DAG in the strict case and with two-arc
requests and only one directed two-cycle in the weak case. In the latter
graph this cycle is the only simple directed cycle.
\end{theorem}
\begin{corollary}\label{cor:ww}
The worst-case minimum integer peak for the all-pairs inclusion of
\cite{BBW,WW} on DAGs is $2^{\Theta(n^2)}$, even restricting the lower
bound to three-layer inputs with unique shortest paths.
\end{corollary}

\begin{table}[t]
\centering
\caption{Worst-case orders for feasible requests. Each entry gives an
order up to constant factors, or a lower and upper bound separated by
a comma. In the last four rows the number of roots is unrestricted.
The boundary row requires that every root be a source.}
\label{tab:main}
\small
\begin{tabular}{@{}lcccc@{}}
\toprule
&\multicolumn{2}{c}{$\log_2\Phi$}&\multicolumn{2}{c}{$b(H)$}\\
\cmidrule(lr){2-3}\cmidrule(l){4-5}
Graph and roots & Weak & Strict & Weak & Strict\\
\midrule
Any, $p\le2$ & $\log n$&$\log n$&$\log n$&$\log n$\\
Any, $p\ge3$ & $pn$&$pn$&$pn$&$pn$\\
DAG, $p\ge3$ & $\log n$&$\log n$&$\log n$&$pn$\\
Planar, fixed width cap $t\ge2$ & $n$&$n$&$n$&$n$\\
Planar DAG, fixed cap $t\ge3$ & $\log n$&$\log n$&$\log n$&$n$\\
Planar DAG, separate boundary arcs & $\log n$&$\log n$&$\log n$&$\log n$\\
Planar, general & $n,n\log n$&$n,n\log n$&$n,n\log n$&$n,n\log n$\\
\bottomrule
\end{tabular}
\end{table}

\section{The transition at the third root}\label{sec:root}
\subsection{Upper bounds that keep all ties}
Start with a real realization and a chosen root set. Write $d_s$ for
distances from $s$, setting all unreachable entries to a common constant
larger than every finite distance. The slacks
$w_{uv}+d_s(u)-d_s(v)$ are nonnegative. Their zeros determine the entire
profile by summing along paths. Call an arc used if some slack is zero.
For each such arc express its new weight as the potential increase of
one root tight there. Require that increase to be at least one.
Require every used-arc slack to remain zero or be at least one, according
to its original sign. The system is feasible by scaling.

Keep a column basis of this system and set other variables to zero.
The image is unchanged, and full column rank excludes lines.
At a vertex take independent active rows. The dimension is at most $pn$.
Every augmented row has norm at most $\sqrt5$, since it compares at most
two potential differences with right side zero or one.
Cramer's rule and Hadamard's inequality give integral potentials of
magnitude at most $5^{pn/2}$ after multiplication by the absolute basis
determinant. Scaling preserves the system. Give every unused arc one
plus the maximum of zero and all its potential increases. All original
zero slacks persist and all others are positive. This proves the
$O(pn)$ bound, including for a full profile. With no used arcs take
all weights one.

For two roots, duplicate a single root if needed. Let $T_i$ consist of
the tight arcs for root $i$. The difference $d_1-d_2$ is nondecreasing
along $T_1\cup T_2^{\rm rev}$. Thus a used arc internal to a strongly
connected component is tight for both roots, and every doubly tight
arc is internal. Within each component the original used arcs are
acyclic by strict increase of $d_1$. Number the vertices from $1$ to
$n$ in topological order of components, using an internal topological
order. Reverse only the component order for the second numbering.
On used arcs take the larger of the two increases. Internally the two
are equal and positive, and between components only the tight root has
positive increase. Assign $n$ elsewhere. This retains the prescribed
signs. A chain of $n-1$ arcs competing with a direct shortcut forces
peak at least $n-1$ for weak requests and $n$ for strict ones.

\subsection{A rectangular array of strict comparisons}\label{sec:strict}
Use rows $0\le i<a$ with three roots $A_i,B_i,C_i$ each, and columns
$0\le j<b$ with five vertices $O_j,V_j,E_j,F_j,G_j$ each.
Connect every root directly to every column vertex. For a root pair
$g,h$ put $\Delta_{gh}=d_g-d_h$. To impose
$\Delta_{gh}(u)>\Delta_{gh}(v)$ add $ut,vt$ into a sink and request
$gvt,hut$ strictly. Adding the two comparisons against the swapped
entrances proves the inequality with gap at least two for integer
weights. Extra incoming arcs at $t$ cannot invalidate this necessity.

Within one row write $X=\Delta_{AB}$, $Y=\Delta_{AC}$ and
$U=\Delta_{BC}=Y-X$. Within a cell omit subscripts. Impose
\begin{align*}
Y(G)&>Y(F),& X(F)&>X(E),& U(F)&>U(V),\\
Y(E)&>Y(V),& U(O)&>U(E),& X(O)&>X(V).
\end{align*}
Put $x_{ij}=Y_i(V_j)-Y_i(O_j)$. The six differences sum to
$Y(G)-Y(O)-2x_{ij}$. To pass to the next column impose
$Y(V_{j+1})>Y(G_j)$ and $Y(O_j)>Y(O_{j+1})$.
Start with $Y_0(V_0)>Y_0(O_0)$.
Between rows $i$ and $i+1$ introduce two vertices $u,v$ reached
directly by the two $A$ and two $C$ roots. Impose
\begin{align*}
Y_i(v)&>Y_i(G_{b-1}),&Y_i(O_{b-1})&>Y_i(u),\\
Y_{i+1}(V_0)&>Y_{i+1}(v),&Y_{i+1}(u)&>Y_{i+1}(O_0),\\
\Delta_{A_{i+1}A_i}(v)&>\Delta_{A_{i+1}A_i}(u),&
\Delta_{C_{i+1}C_i}(u)&>\Delta_{C_{i+1}C_i}(v).
\end{align*}
The last two inequalities increase $Y(v)-Y(u)$ across rows.
Consequently the next $x$ in row order is at least $2x+16$ for
integer weights, counting six within-cell gaps and at least two transfer
gaps. From $x_{00}\ge2$, after $k$ transfers $x\ge18\cdot2^k-16$.
The final output is at least $18\cdot2^{ab}-20$ and at most $2(B-1)$
for peak $B$. Thus $B\ge9\cdot2^{ab}-9$.

\paragraph{Packing the sinks.}
Use private sinks for the start and row transfers. The six cell
comparisons and two column transfers share sinks by comparison number,
$t=i-j$ and parity of $i$. Distinct rows at one sink have disjoint
entrances since their columns differ by at least two. No root occurs
twice at the same sink. The number of vertices is at most
$3a+5b+2(a-1)+6(a-1)+1+16(a+b-1)\le27a+21b$.

A single integer realization must exclude all cross-row competitors.
Set $K=1024\cdot2^{ab}(a+b+1)$, $D=8K(a+b+1)^2$,
$z=26\cdot2^{ib+j}-24$, $h=-2j$ and $c=K(1+(i-j)^2)$.
The incoming costs from $A,B,C$ are $(c,c-X,c-Y)$, with
\[
\begin{array}{c|rrrrr}
 & O&V&E&F&G\\ \hline
 X&0&-2&z+4&z+6&0\\
 Y&h&h+z&h+z+2&h+2z+10&h+2z+12
\end{array}
\]
The next $z$ is $2z+24$. The six gaps equal two and the column gaps
are ten and two. For a row transfer use the last cell's $h,z$ and set
\[
\begin{array}{c|rrrr}
&d_{A_i}&Y_i&d_{A_{i+1}}&Y_{i+1}\\ \hline
u&K&h-2&K&2\\
v&K&h+2z+14&K+2&2z+22
\end{array}
\]
with $d_C=d_A-Y$. This gives six transfer gaps of two.
To realize a comparison on $u,v$ with first root $g$ and sink $r$, set
$w_{ur}=L_i-d_g(u)+1$ and $w_{vr}=L_i-d_g(v)$. Use $L_i=D$ for private
sinks and $L_i=D+(2t-1)Ki$ for a shared sink of diagonal $t$.
These prices are positive since $|(2t-1)i|\le2(a+b+1)^2$ and all
entrance costs are below $2K(a+b+1)^2$.
The intended roots prefer their requested entrances. For another
participating row $i'=i+\ell$, borrowing an entrance in column $j+q$,
$q\in\{0,1\}$, gives cost minus $L_{i'}$ equal to
\[
 K\big((t+\ell-q)^2-(t-q)^2-(2t-1)\ell\big)+e
   =K\big(\ell^2+(1-2q)\ell\big)+e,\qquad |e|\le K/8+1 .
\]
Each entrance perturbation is below $K/16$ in magnitude. Nonzero even
$\ell$ makes the bracket at least two, whereas an own entrance costs
at most $L_{i'}+K/8+1$. This exhausts all paths to the sink.

Take $a=\min(\lfloor p/3\rfloor,\lfloor n/128\rfloor)$ and
$b=\lfloor n/128\rfloor$, and pad with isolated vertices. Then
$ab=\Omega(pn)$ uniformly. For Corollary~\ref{cor:ww} take $p=n$.
Multiply all costs by $2^m$ and add $2^j$ to arc $j$, $0\le j<m$.
Distinct simple paths between common endpoints have distinct arc sets.
Their perturbations differ by less than $2^m$, so ties break and strict
winners survive. All-pairs inclusion now enforces every requested
winner. The full-profile upper bound gives the converse.
The same asymptotic peak bound holds for the gap-one version of
\cite[Definition 1.4]{WW}. Even with positive real prices, requiring
each losing path to cost at least one more than the winner gives two
units per paired comparison. The final output is still at least
$18\cdot2^{ab}-20$, now bounded above by $2B$. The integer upper
bound already gives unit gaps.
The weak construction and the real lower bound appear in
Appendix~\ref{app:weak}.

\section{Planar graphs and boundary sources}\label{sec:planar}
\begin{theorem}\label{thm:tw}
Any profile on a graph of treewidth $t$ with $m>0$ admits positive
integer weights of bit length
$O(m\log(2+(t+1)^2n/m))$. Thus fixed treewidth costs $O(n)$ bits
and planar digraphs cost $O(n\log n)$ bits. Planar graphs of treewidth
two require $\Omega(n)$ bits in both models. Planar DAGs of treewidth
three require $\Omega(n)$ bits for strict requests.
\end{theorem}
Choose a canonical shortest path for each reachable pair by breaking
ties with a secondary sum of distinct powers of two. Let $p_{uv}$ be
its arc vector. A subpath is canonical by replacement and positive
cycle deletion. The rows
\begin{equation}\label{eq:row}
 D_{s,uv}=p_{su}+\mathbf1_{uv}-p_{sv}
\end{equation}
encode all arcs with tail reachable from $s$. Keep every original zero
as an equality and make all positive rows at least one. Add unit lower
bounds on the weights. Summation along a path proves exact profile
preservation. The point of bounding determinants here is that a long
path can be covered almost entirely by segments drawn from a small
dictionary. At scale $L$, tree decomposition bags of total count
$O(n/L)$ supply the endpoints of these segments. If their arc vectors
have rank $q_L$, the price in bits is
$O(m+\sum_{j<\lceil\log n\rceil}q_{2^j})$, with $j\ge0$.
Appendix~\ref{app:width} proves this estimate and the lower bounds.
Appendix~\ref{app:minor} shows why a bound on \emph{all} minors of
\eqref{eq:row} cannot close the planar logarithmic gap.

\begin{theorem}[Boundary sources]\label{thm:boundary}
Delete isolated vertices from a planar DAG. Suppose it embeds in a
closed disk with all sources on one boundary arc and all sinks on a
disjoint boundary arc. Every profile from all sources to all vertices
admits positive integer weights of peak at most $m$.
For a family $H$ of weak requests starting at sources define
\[
 K_H=\{w\in\R^E:w(P)\le w(Q)\text{ for all requested }P
                  \text{ and competitors }Q\},\quad
 \A_H=K_H\cap\{0,1\}^E.
\]
Writing $\dd\phi(uv)=\phi(v)-\phi(u)$, one has
\[
 K_H=\dd\R^V+\cone(\A_H),\qquad
 K_H\cap\Z^E=\dd\Z^V+\sum_{a\in\A_H}\Z_{\ge0}a .
\]
\end{theorem}
Here the cone allows negative weights. A topological potential can
make them positive on a DAG. The boundary condition allows grids of
arbitrarily large treewidth. The chain with a shortcut shows that
the order of the peak bound is sharp.

\begin{proof}
Add a common source and sink outside the disk, with arcs to the old
sources and from the old sinks, and a direct arc between the two new
vertices. The boundary intervals allow this without crossings.
Process in topological order, taking all old sources immediately after
the new one. Every nonempty prefix and suffix is connected. Contract
the prefix to one vertex and cut the cyclic order of its outgoing arcs
at the new direct arc. In this list the incoming arcs of the next vertex
are consecutive. Indeed, contract the suffix beyond that vertex.
The parallel incoming arcs between the prefix and the next vertex
bound regions on the sphere, and the contracted suffix and all other
frontier arcs lie in one region. This region contains the cutting arc.
Contracting the next vertex replaces its incoming block by its outgoing
block. Keep a column for each old sink up to the end.

Number the $p$ sources in this frontier order. Temporarily allow a
virtual start $i$ to enter at source $j$ at cost $H_0|i-j|$ with
$H_0>2\sum_e|w_e|$, integral for integral input. All entries are now
finite. At any vertex reachable from $i$, every optimal entry for row
$i$ uses source $i$. Copy a vertex's distance column to each outgoing
arc, add the arc costs and minimize adjacent incoming columns in
right-associated order at the next vertex.

For adjacent columns $U,V$ let $g_i=U_i-V_i$ and $z_i=g_{i+1}-g_i$.
Initially the gap at sources $j,j+1$ has $z_j=2H_0$ and all other
entries zero. New gaps from copying are zero. Normalize each column by
subtracting its first entry. At a merge of candidates with original
first entries $\widetilde U_1,\widetilde V_1$, write
\[
 h=\widetilde V_1-\widetilde U_1,\qquad
 a=(-h)_+,\quad b=h_+,\qquad W=\min(U+a,V+b).
\]
Then $g_1=W_1=0$. The sign of $g_i-h$ determines the winner or tie.
Since $U-W=(g-h)_+-a$ and $W-V=\min(g,h)+a$, the disappearing
gap adds to its left and right neighbors, respectively,
\begin{equation}\label{eq:flow}
 L_i=(g_{i+1}-h)_+-(g_i-h)_+,\qquad
 R_i=\min(g_{i+1},h)-\min(g_i,h).
\end{equation}
If $z_i\ge0$ then $L_i,R_i\ge0$ and $L_i+R_i=z_i$.
This proves the Monge inequalities by induction. Missing neighbors
receive flow at an exit. At most one row per merge splits positively
in both directions, since it requires $g_i<h<g_{i+1}$.

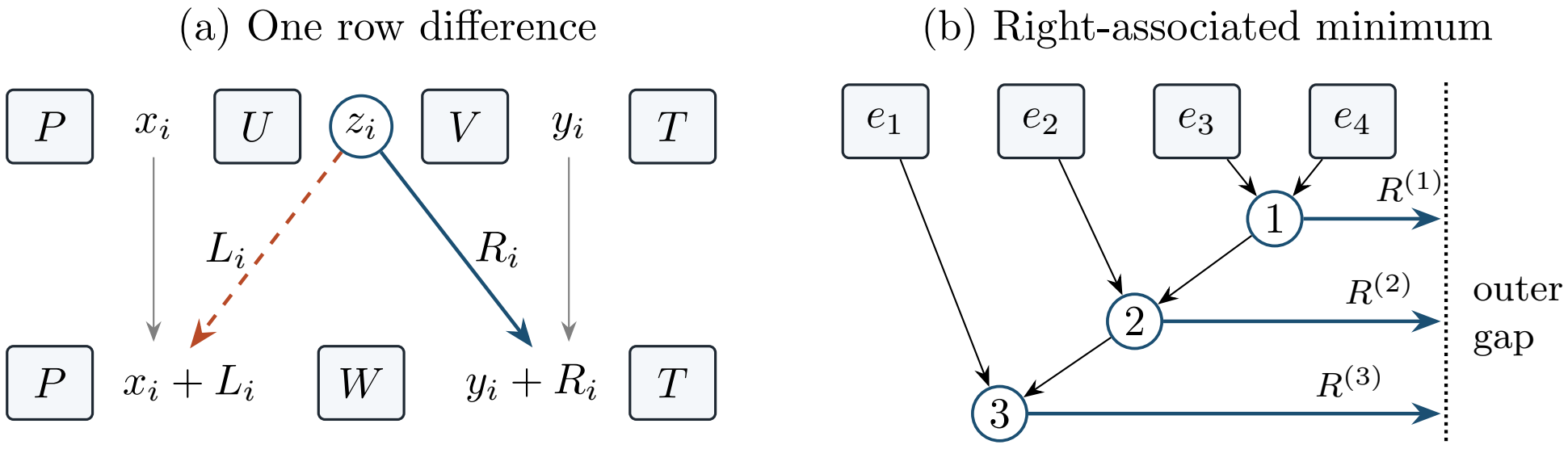
\begin{figure}[ht]
\centering
\begin{tikzpicture}[x=.85cm,y=.84cm,>=Stealth,
  every node/.style={font=\small},
  col/.style={draw={rgb,255:red,31;green,41;blue,51},fill={rgb,255:red,244;green,247;blue,250},rounded corners=1.5pt,minimum width=7mm,minimum height=6mm,line width=.6pt},
  mass/.style={circle,draw={rgb,255:red,27;green,79;blue,114},fill=white,line width=.7pt,inner sep=1.6pt},
  go/.style={->,line width=.85pt,draw={rgb,255:red,27;green,79;blue,114}},
  other/.style={->,line width=.85pt,draw={rgb,255:red,184;green,74;blue,39},dashed}]
\node at (3.25,3.9) {(a) One row difference};
\foreach \x/\s in {0/P,2/U,4/V,6/T}
  \node[col] at (\x,2.95) {$\s$};
\node[mass] (z) at (3,2.95) {$z_i$};
\node at (1,2.95) {$x_i$};
\node at (5,2.95) {$y_i$};
\node[col] at (0,.45) {$P$};
\node[col] at (3,.45) {$W$};
\node[col] at (6,.45) {$T$};
\node (l) at (1.35,.45) {$x_i+L_i$};
\node (r) at (4.65,.45) {$y_i+R_i$};
\draw[other] (z) -- node[left] {$L_i$} (l.north);
\draw[go] (z) -- node[right] {$R_i$} (r.north);
\draw[->,gray] (1,2.65) -- (1,.85);
\draw[->,gray] (5,2.65) -- (5,.85);
\begin{scope}[shift={(8.05,0)}]
\node at (3.1,3.9) {(b) Right-associated minimum};
\foreach \x/\i in {0/1,1.5/2,3/3,4.5/4}
  \node[col] (e\i) at (\x,3) {$e_{\i}$};
\node[mass] (a) at (3.75,2.05) {$1$};
\node[mass] (b) at (2.4,1.05) {$2$};
\node[mass] (c) at (1.1,.15) {$3$};
\foreach \u/\v in {e3/a,e4/a,e2/b,a/b,e1/c,b/c}
  \draw[->] (\u)--(\v);
\draw[densely dotted,thick] (5.4,3.38)--(5.4,-.15);
\foreach \v/\y/\i in {a/2.05/1,b/1.05/2,c/.15/3}
  \draw[go] (\v.east)--node[above,pos=.78,font=\scriptsize] {$R^{(\i)}$} (5.35,\y);
\node[align=left,anchor=west,font=\footnotesize] at (5.5,1.1) {outer\\gap};
\end{scope}
\end{tikzpicture}
\caption{The mass in a disappearing gap splits between its neighbors.
The rightward transfers in merges 1, 2 and 3 stay outside the block
of four incoming arcs. A flow path can contribute to only one of
these transfers.}
\label{fig:flow}
\end{figure}

Maintain these flows in a time-ordered network with one node per
gap and row difference at each time. Unchanged mass passes forward.
At a merge also retain the two excesses
$\sigma_L=(-h)_+$ and $\sigma_R=(h-g_p)_+$. Telescoping gives
\[
 a=\sigma_L,\qquad b=\sigma_R+\sum_{i<p}R_i .
\]
Positive excess occurs only when all rows strictly agree on the
winning side. Sum the fees along each leaf-to-root path of a vertex's
binary merge tree. At each node the fee is a child's original first
entry minus the parent's. If $\phi(v)$ is the original virtual first
distance, the sum on an original arc $uv$ is exactly
$w_{uv}+\phi(u)-\phi(v)$. Thus this reconstruction is linear in the
flow and excesses.

Any replacement with the same positive support keeps every comparison.
To see this, use half the new initial mass in gap $j$ as the spacing
between sources $j,j+1$, take line distances and normalize columns.
Then $g_i$ is the prefix sum of the current gap masses. The threshold
$b-a$ is the sum sent right, adjusted by the excesses. Before a tie
interval all mass goes right, on it all differences vanish, and after
it all mass goes left. The endpoints of the interval persist by the
positive support. For a strict switch the split row still has two
positive parts. A uniform strict winner is certified by its positive
excess. These cases include one source and reproduce \eqref{eq:flow}
inductively. The same virtual optimal paths survive. Removing the
virtual entry costs preserves every real source profile because each
reachable pair's optimal paths still start at its own source.

Decompose the flow into weighted paths, initially one per positive
input gap. At a split route incoming pieces in order, cutting at most
one piece. Integer input gives integer pieces. Treat each positive
excess as one further term. A unit excess charges at most one per
original arc. A unit path also charges at most one, since once sent
right it lies outside this vertex's remaining merges
(Figure~\ref{fig:flow}). Hence all unit images are binary. Each lies
in the weak cone for the entire original profile. Indeed, add
$\varepsilon>0$ times the original flow and excesses to this unit,
use support preservation, then let $\varepsilon$ tend to zero in the
closed cone. Summing with the original coefficients and adding back
$\dd\phi$ proves both forward inclusions. The reverse inclusions follow
from linearity and cancellation of potentials.

For a connected component the potential quotient has dimension
$m-n+1$, by setting tree arcs to zero. Eliminate dependent generators
in the real conic combination by subtracting a dependence until a
positive coefficient vanishes. At most $m-n+1$ terms remain. Set their
positive coefficients to one. Every original winner's advantage
over any competitor is a sum of nonnegative contributions. Vanishing
or positivity is unchanged. Add topological differences from a numbering
in $1,\ldots,n$ to obtain positive peak at most $m$. Apply componentwise.
This last elimination serves only to compress the profile. Integrality
of the semigroup decomposition was established before elimination.
\end{proof}

\paragraph{Constructive bounds.}
There are $M=m-(n-p)$ binary merges, since a vertex of indegree $d>0$
uses $d-1$. At each merge at most one extra flow piece is created.
A positive excess rules out a split, so there are at most $p-1+M$
weighted terms including all excesses. With a given embedding and
rational prices, the sweep uses polynomial bit time. The product of
the input denominators is a common denominator throughout the sweep.
All path sums, flows and pieces then have polynomial bit length.
For compression one may solve a rational LP over the listed binary
terms in spanning-tree quotient coordinates. Its equations express
the given class with nonnegative coefficients. At a vertex there
are at most $m-n+1$ positive coefficients per connected component.
This avoids enumerating the binary points of $K_H$.

Another way to retain the positive support is to choose one complete
flow path per initial gap and one through each side of each positive
split. Every such path can be extended in both directions by conservation.
By induction in time one-outlet nodes are covered automatically.
Assign two units to each chosen path and one to each positive excess.
With $s$ splits, the flow input is $2(p-1)+4s$. A path charges at
most one unit at any vertex, so adding the excesses and topological
differences gives a linear peak even before quotient compression.

\section{Fractional targets and continuous weights}\label{sec:fraction}
Let $b_\delta(n)$ be the worst minimum number of bits needed to attain
at least $\delta$ times the unrestricted optimum for unit-score weak
requests, with at most one path per ordered pair.
\begin{theorem}\label{thm:fraction}
For each fixed $0<\delta<1$,
\[
 n^2\,2^{-O_\delta(\log n/\sqrt{\log\log n})}
     \le b_\delta(n)\le O(n^2).
\]
For $\delta\ge1-1/(76\cdot48^2)$ the lower bound improves to
$n^2\,2^{-O(\sqrt{\log n})}$. All lower-bound requests can be
simultaneously shortest.
\end{theorem}
A single broken link can interrupt the rectangular construction.
Instead we give each row many forward connections, and use the same
idea between rows. At a crossing of two chains, three root distances
enforce doubling by one slack inequality. Long paths survive deletion
both inside rows and across rows. To force a small target fraction,
we concatenate requests through many local graphs. Deleting one
coordinate hides a possible change of chain. The other coordinates
force any competing path with fixed endpoints to traverse the intended
local terminals. A second-moment estimate using matrix Bernstein
controls all patterns of local failures simultaneously. The parameters
and proofs are in Appendices~\ref{app:fraction} and~\ref{app:near}.

\begin{theorem}\label{thm:real}
For feasible mixed requests, replacing all strict conditions by weak
ones preserves $\Phi$. Both the infimum and its attainment are decidable
by rational linear programming in polynomial bit time. The worst DAG
infimum is $n-1$ for $n\ge2$. On the strict three-layer arrays it is
one. Adding four vertices and eight arcs, including one two-cycle,
can force $\log\Phi=\Omega(pn)$ without adding roots.
\end{theorem}
Appendix~\ref{app:weak} gives the construction and proof. A different
effect appears under a fixed integer ceiling. Appendix~\ref{app:tower}
constructs a graph on 1,015 vertices with positive request scores one
and two. Its optimum falls from 2,274 to 2,273 when the peak is capped
at $2^{63}-1$. The same family separates exact pricing from all
integer tests in a prescribed finite range.

\paragraph{Finite checks.}
For the $12$ by $12$ strict rectangle, direct enumeration at the sinks
checks $15{,}990$ comparisons for $2{,}390$ requests on $533$ vertices.
A separate check examines all $17{,}064$ reachable terminal pairs of
the small projected array and verifies $96$ complete tracks across two
layers. Here $G=\mathbb Z/6\mathbb Z$, the allowed steps are
$0,1$, and $d=2$. This tests the two-step displacement and the
absence of cheaper switches. Its parameters are too small for the
asymptotic sampling guarantee.

On the planar strips we compared every source's tight arcs and path multiplicities under both weight assignments. On a $521$-vertex, $995$-arc strip, the support construction reduced a $307$-bit input peak to $402$, while the separate binary decomposition produced $494$ terms whose unit sum (shifted by a topological potential) preserved the identical profile at peak weight $436$. Standalone exact-arithmetic scripts accompanying this manuscript verify all finite examples reported above.

\paragraph{Open questions.}
Do arbitrary planar digraphs admit $O(n)$ bits, or can a profile force
superlinear bit length? The large minors in Appendix~\ref{app:minor}
occur even at small feasible weights. For fixed $\delta<1$, can the
subpolynomial loss in Theorem~\ref{thm:fraction} be removed, or is
there a universal $o(n^2)$ bit bound? These questions concern the size
of the smallest witness, independently of the cost of finding it.

\clearpage
\appendix
\section{The role of one directed cycle}\label{app:weak}
\subsection{Weak requests on two arcs}
Reuse the rectangle of Section~\ref{sec:strict}, now with equality
comparisons. To impose $\Delta_{gh}(u)=\Delta_{gh}(v)$ use the same
sink but request all four routes $gut,gvt,hut,hvt$ weakly.
Their prefixes must be shortest, so subtracting the two ties eliminates
the terminal arc costs. At every cell impose
\begin{equation}\label{eq:seven}
\begin{gathered}
 X(V)=X(O),\quad Y(E)=Y(V),\quad U(E)=U(O),\quad X(F)=X(E),\\
 U(F)=U(V),\qquad Y(G)=Y(F),\qquad U(G)=U(O).
\end{gathered}
\end{equation}
After subtracting $O$'s two coordinates, $V,E,F,G$ have coordinates
$(0,x),(x,x),(x,2x),(2x,2x)$, respectively. This follows successively
from $X+U=Y$. Replace the two column transfers and six row transfers
by equalities. They now pass exactly twice $x$ to the next cell.
Share sinks by the same rule for the nine comparison types at cells.
The six transfers between rows remain private.

For the start use two new vertices $u,v$, both directions between them
and direct arcs from both $A_0,C_0$ to each of them. Request
$A_0uv,C_0vu$ and two private equalities
$Y_0(u)=Y_0(O_0)$ and $Y_0(v)=Y_0(V_0)$.
The two paths give $x_{00}=w_{uv}+w_{vu}$. After normalizing the
minimum arc price to one, the final output is at least $2^{ab+1}$.
The upper bound $2(B-1)$ on that output proves $B\ge2^{ab}+1$ even
for reals. The vertex count is at most $29a+23b$ by adding $3a$ roots,
$5b+2a$ middle vertices, $18(a+b-1)$ shared and $6(a-1)+2$ private
sinks. There are $9ab+4a-4$ equalities, each giving four requests,
besides the two starting paths.

For a realization use the same $K,D,c$ as in the strict case with
$x_{ij}=2^{ib+j+1}$. Use the displayed relative coordinates of
$V,E,F,G$, put $O=(0,0)$ and give roots costs $(c,c-X,c-Y)$.
Give the cycle unit prices. To $u,v$ give $A_0$ costs $(K,K+1)$ and
$C_0$ costs $(K,K-1)$. Direct costs remain shortest. At each row
transfer use $(K,K)$ from both $A$ roots and
$(K,K-2^{(i+1)b+1})$ from both $C$ roots.
Complete each equality's two entrances $y$ to total $L_i$ for its
first root $g$ by charging $L_i-d_g(y)$. The other root ties by the
equality. The shared-sink estimate in Section~\ref{sec:strict} applies
with no unit correction. These are all competitors, proving
Theorem~\ref{thm:root}.

\subsection{Infima and strict realizations}
Let $\bar H$ relax every strict request of a feasible $H$.
Minimize $t$ subject to $1\le w_e\le t$ and all weak comparisons.
Any feasible $t$ supplies a compact sublevel set, so a rational optimum
$w^0$ exists. If $w^1$ realizes $H$, the combinations
$(1-\theta)w^0+\theta w^1$, $0<\theta\le1$, satisfy every strict
comparison and converge to $w^0$. Continuity of the aspect ratio and
inclusion give $\Phi(H)=\Phi(\bar H)$. Two internally disjoint two-arc
paths, one requested strictly, show that the infimum one need not be
attained.

Fix $t$ at the relaxed optimum and maximize $s\in[0,1]$, imposing
$w(P)+s\le w(Q)$ for alternatives to each strict request. There are
finitely many simple alternatives, so attainment is equivalent to a
positive optimum. For each arc $e$ of $P$ use a separate potential
on $G-e$ with increases at most the arc costs and total increase
between the endpoints at least $w(P)+s$, or $w(P)$ in the weak case.
Each different simple path omits some arc of $P$. Summation proves
necessity of the path inequalities from the potentials. Conversely
distances work, assigning unreachable vertices a common sufficiently
large value. This polynomial-size rational LP proves the algorithmic
assertion. With no arcs the assertion is immediate. On a DAG all
topological differences are positive integers at most $n-1$ and every
path between fixed endpoints ties. The chain example therefore gives
the exact worst infimum for $n\ge2$. All-one costs work in the
relaxation of the three-layer example.

For a strict real lower bound retain that example and add private
$u,v$ with arcs $A_0u,C_0v,uv,vu$. The unique prefixes now give
$Y_0(v)-Y_0(u)=w_{uv}+w_{vu}$. Two more sinks impose
$Y_0(V_0)>Y_0(v)$ and $Y_0(u)>Y_0(O_0)$, using unique prefixes
where necessary. The requests have at most three arcs.
With minimum weight one, $x_{00}>2$. All strict doublings still hold
over the reals, forcing $B>2^{ab}+1$ and infimum at least $2^{ab}+1$.
For feasibility multiply the old realization by four. The two original
$Y$ values at $O_0,V_0$ are then $0,8$. On the four new arcs in order
use $20,16,1,1$, giving $Y_0(u)=3$ and $Y_0(v)=5$. The private
strict-sink construction with a sufficiently large common target cost
now works. This completes Theorem~\ref{thm:real}.
\section{Profiles on graphs of small treewidth}\label{app:width}
\subsection{A rank bound at each scale}
For each $L=2^j$, $0\le j<\lceil\log n\rceil$, take a family of
canonical paths whose incidence vectors have rank $q_L$. Require that
every canonical path contain arc-disjoint subpaths from this family
leaving at most $L$ arcs uncovered. The families may differ across
scales. Consider any square $m$-row basis matrix $M$ of the system
\eqref{eq:row} with unit lower bounds, also allowing a column to be
replaced by the right-hand side. In each row keep only the covered
parts of its two paths and use zero in the replaced column. This
gives $M_0$ of rank at most $q_L$. The squared error per row is at
most $3(2L+1)+1\le10L$, by the norm inequality for three vectors
and the extra right-hand-side entry.

Write $\sigma_i$ for the $i$th largest singular value. For $i>2q_L$
the span of the first $i$ right singular vectors intersects
$\ker M_0$ in dimension at least $i/2$. Summing squared images of
orthonormal vectors in this intersection gives
\[
 (i/2)\sigma_i^2\le\norm{M-M_0}_F^2\le10mL .
\]
At $L=2^{\lceil\log n\rceil}$ the empty family suffices. Take $j_i$
least with $i>2q_{2^{j_i}}$. Then
$\sum_i j_i=\sum_j|\{i:j_i>j\}|\le2\sum_jq_{2^j}$. Hence
\[
 |\det M|\le\frac{(20m)^{m/2}}{\sqrt{m!}}\,
               2^{\sum_i j_i/2}
       \le(20e)^{m/2}\,2^{\sum_jq_{2^j}} .
\]
The scaled original weights are feasible and unit lower bounds exclude
lines. At a vertex clear the basis determinant in Cramer's rule. The
replaced determinants give integer weights, and all strict gaps remain
at least one. This proves the claimed rank bound.

\paragraph{Building the path families.}
For $L\ge2$ put $s=\lfloor L/2\rfloor$. Root a tree decomposition
of width $t$ and assign each graph vertex unit mass in one bag
containing it. Process bags bottom up, marking a bag whenever its
accumulated mass reaches $s$ and passing zero up from a mark. Marked
masses are disjoint, and each remaining component holds less than $s$.
Close the marks under lowest common ancestors. At most $2n/s$ bags are
marked since new marks are branching vertices of the connecting subtree
after suppressing unary unmarked vertices. Every remaining component
touches at most one marked ancestor and one marked descendant, since
two downward neighbors would force a marked common ancestor inside it.

Call vertices appearing in marked bags gates. All occurrences of a
nongate lie in one remaining component and adjacent nongates have the
same component. A gate adjacent to one of them belongs to a marked bag
bordering that component, by connectedness of bags containing the gate.
If adjacent gates share only an unmarked bag, the same argument applies
to both. Thus consecutive gates along a path belong to one marked bag
or to the union of the two bags adjacent to a single component. With
$r$ marks there are at most $r-1$ such distinct bag pairs, by contraction
in the decomposition tree. List one canonical subpath per ordered gate
pair. The two end portions miss at most $2s$ arcs, and a path missing
all gates has fewer than $s$ vertices. Therefore
\[
 q_L\le\min\{m,O((t+1)^2 n/L)\}.
\]
At $L=1$ use all paths. Summing the minimum by splitting the geometric
series at $(t+1)^2 n/m$ proves Theorem~\ref{thm:tw}'s upper bound.
Removing redundant leaf bags exposes a vertex of degree at most $t$,
so $m\le2tn$ by induction. Planarity gives $m\le6n$.
Substitution gives the stated linear and $O(n\log n)$ bounds even for
sparse graphs, using boundedness of $x\log(2+1/x)$ on $(0,1]$.

If deleting $k$ arcs gives width $t$, also mark a bag for each deleted
endpoint before taking ancestor closure. List the deleted arcs that
are canonical as singletons. Remaining segments have the same gate
count argument, giving an added $O(k(t+1)^2\log(n+1))$ bits.
If deleting $k$ vertices suffices, list first-to-last visits to the
deleted set using at most $k^2$ paths. The two remaining ends are
canonical in the reduced graph, or replacement would improve the
original path. For $L\ge8$ use $s=\lfloor L/8\rfloor$ there, missing
at most $4s+2$ arcs including access arcs. This adds
$O(k^2\log(n+1))$ bits to the treewidth bound.

\subsection{Planar chains of width two}
For each of $d$ steps start with terminals $A,B$, add $C,D,E$ and
place both arc directions between each pole $A,C$ and each middle
vertex $B,D,E$. The next input is $A,C$. Initially $A,B$ have a
bidirected edge. For weak requests include the direct pole edge in
both directions. Request in both directions every direct pole route
and every route between the poles through one middle vertex. Also
request the routes between different middle vertices through either
pole. Write $T_{uv}=d(u,v)+d(v,u)$ and
$a_i=T_{Ai}, c_i=T_{Ci}$. Subpaths of winners are shortest. Hence
\[
 a_i+c_i=T_{AC},\qquad a_i+a_j=c_i+c_j\quad(i\ne j).
\]
The three pair sums force $a_i=c_i$ throughout. Thus $T_{AC}=2T_{AB}$.
With minimum weight one, one final direct arc costs at least $2^d$.
At step $j$ give each pole-to-middle arc in both directions cost
$2^{j-1}$ and each direct pole arc $2^j$. These assignments agree on
shared arcs. An excursion outside a block can be replaced by the
common direct edge or deleted when it returns to the same vertex.
Induction proves all requested ties in the whole graph.

For strict requests omit direct pole edges. Request $ABC,BAD,BAE,DCE$
and their reversals. Replace a virtual input $AB$ at each later step
by the previous requested pole path and similarly for $BA$.
All expansions are simple because the new vertices are fresh.
With $z_i=a_i-c_i$, strict comparison against the opposite pole gives
\[
 z_B+z_D<0,\qquad z_B+z_E<0,\qquad z_D+z_E>0.
\]
Every quantity here uses a requested subpath. Thus $z_B<0$ and
$T_{AC}=a_B+c_B>2T_{AB}$. The last $BC$ is an actual bidirected edge.
For integer costs the three comparisons have two units of total gap
each, giving $2z_B\le-6$ and $T_{AC}\ge2T_{AB}+3$.
For a symmetric realization with input cost $s$ in each direction,
give $BC,AD,AE$ cost $3s$ and $CD,CE$ cost $2s$. The chosen routes
cost $4s$ each. The other pole or middle options cost at least $5s$,
and traversing an extra middle vertex costs still more. The input edge
itself is uniquely shortest. Start at $s=1$ and multiply by four each
step. In a glued graph any detour through an earlier block between the
two attachments costs strictly more than its prescribed input path
unless it is that path. A detour through the new block is strictly
longer as well. This proves uniqueness inductively.

Both graphs have $3d+2$ vertices. With virtual edges temporarily added
the bags $\{A,C,i\}$ for $i=B,D,E$ share the pole pair and attach
to the old decomposition at the input pair. The graph can be drawn
by repeatedly inserting a vertex adjacent to both ends of an edge
in an incident face. Removing virtual edges preserves planarity and
width at most two. Cycles force width two. These arguments also give
the linear lower bounds for $\log\Phi$ in Table~\ref{tab:main}.

\subsection{A strict planar DAG of width three}
Start with $BA$ of cost $U$. For $0\le i\le d$ add $S_i,T_i$ and
$S_iA,S_iB,AT_i,BT_i$. Request $BA,BT_0,S_iAT_i$ strictly.
For each step $i<d$ add fresh $X,Y,D,s,t$ and arcs
\[
\begin{array}{c|cccccccccc}
 &BX&XA&XY&AY&DY&DB&sA&sD&tX&tD\\ \hline
\text{cost}&p&c&r&a&l&q&&&&
\end{array}
\]
The last five rows below specify the five further strict requests.
Use $L_i=w_{BT_i}-w_{AT_i}$, $z_i=U-L_i$,
$f_i=w_{S_iA}-w_{S_iB}$, $g=w_{sA}-w_{sD}$ and $h=w_{tX}-w_{tD}$.
\[
\begin{array}{lll}
\text{winner}&\text{competitor}&\text{integer comparison}\\ \hline
BA&BXA&U+1\le p+c\\
S_iAT_i&S_iBT_i&f_i+1\le L_i\\
S_iBXY&S_iAY&p+r+1\le f_i+a\\
sAY&sDY&g+a+1\le l\\
sDBT_{i+1}&sAT_{i+1}&q+L_{i+1}+1\le g\\
tDY&tXY&l+1\le h+r\\
tXAT_i&tDBT_i&h+c+1\le q+L_i
\end{array}
\]
The first three give $a+c-r\ge z_i+3$, the last four
$L_i-L_{i+1}\ge a+c-r+4$. Since $BT_0$ beats $BAT_0$, $z_0\ge1$.
Thus $z_{i+1}\ge2z_i+7$, whence
$2B-1\ge z_d\ge8\cdot2^d-7$ for peak $B$.

For existence take $z_i=8\cdot2^i-7$, $U=z_d+5$ and $L_i=U-z_i$.
Use
\begin{align*}
 w_{S_iB}=w_{AT_i}&=U,&w_{S_iA}&=U+L_i-1,& w_{BT_i}&=U+L_i,\\
 p&=U-1,& c=r&=2,&a&=z_i+3,\\
 q&=1,& l&=q+L_i-2,&w_{sD}=w_{tD}&=U,\\
 w_{sA}&=U+l-a-1,&w_{tX}&=U+l-r+1.
\end{align*}
Every displayed comparison has gap one. To check other routes,
$BA$ beats every $BXA$, and $BT_j$ beats going via $A$.
The cheapest route from $B$ to a specific $Y$ uses that step's $X$
since $p+r=U+1<U+a$. From $D$ to $Y$ the direct arc wins by
$l<q+p+r$, and to $T_j$ the route uses $BT_j$. From $X$, $XY$
wins since $r<c+a$, and only $A$ leads to $T_i$. The table therefore
settles every first-arc choice from $S_i,s,t$.

The order $(S_i,s,t),D,B,X,A,(Y,T_i)$ is topological.
Suppressing $s,t$ gives $K_5$ minus $BY$ on each step, drawn with
$B,Y$ on opposite sides of triangle $AXD$. Glue at $AB$.
Use bags $\{A,B,X,D\}$, $\{A,X,D,Y\}$ and leaf bags
$\{A,D,s\},\{X,D,t\}$, with the first attached to a central $AB$
bag. Each $S_i,T_i$ has its own bag with $A,B$. A $K_4$ minor gives
the matching width. There are $7d+4$ vertices and $14d+5$ arcs.
This completes the planar bounds.
\section{Retaining any fixed positive fraction}\label{app:fraction}

\paragraph{Design.}
A row consists of a set of active cells. In one row the input magnitude
$L_i$ is positive, and the output $H_i$ is at least its input times
two for each step of a surviving cell path. A second path carries this
growth between rows. For amplification, many requests share a graph at
one position in a layered construction. A request selects one local
path at each of its positions. We first give the local graph, then
prove that the global paths are simultaneously shortest and have
different ordered endpoint pairs. Finally we choose the paths to
control all possible failures of the local requests.

\begin{table}[ht]
\centering\small
\caption{Parameters in order of dependence. Probabilities refer to
choosing local paths. All final requests have unit score.}
\label{tab:params}
\begin{tabular}{@{}ll@{}}
\toprule
Quantity & Choice or meaning\\
\midrule
$\delta,b,d$ & Fixed target in $(0,1)$, integer $b$ large,
$d=\lfloor\sqrt{\log b}\rfloor\ge2$\\
$c_d,\epsilon_d$ & $8^{-d}$ and $1/(4\cdot32^d)$ for path survival\\
$H,L$ & $6+28d$ row roles and $40+4d$ cell roles\\
$\eta,\tau$ & $\epsilon_d^2/(H+L)$ and $\eta^2\delta/8$\\
$R$ & $\lfloor4/(\eta^2\delta)\rfloor+1$ layers\\
$h,Q$ & $b^2$ word coordinates and modulus $8Rb$\\
$P,q$ & $|G|=Q^{h+1}$ and $|\A|=2h!/(b!)^b$ allowed steps\\
$M,M_{\rm lab}$ & $P^d$ rows and $P^d(H+Lq^d)$ local labels\\
$J,W$ & $P^{d-1}q^{d-1}$ tracks per line and load bound $(H+L)Pq$\\
$S$ & Slopes chosen by \eqref{eq:sampling}, at most
$2^{O_\delta(d)}P^4\log P$\\
$F,T$ & $RS^2$ lines and $FJ$ global requests\\
$b_*$ & $\lfloor c_dP^d(c_dq^d-1)\rfloor$ necessary bits\\
\bottomrule
\end{tabular}
\end{table}

\subsection{Two finite constructions}
\begin{lemma}\label{lem:reflected}
Let each axis have an even number $N\ge64$ of ordered elements.
Consecutive disjoint pairs of elements carry opposite binary marks.
Order a product of $d$ axes by its first coordinate, reversing the
recursive order in a slice if its first mark is one. In dimension one
use ordinary order. Orient every pair differing in just one coordinate
forward in this order. Deleting at most $\epsilon_d N^d$ points leaves
a directed path on at least $c_dN^d$ vertices.
\end{lemma}
\begin{proof}
Inductively specify entry and exit sets of equal size. At deletion
fraction $z\le\epsilon_d$, discard at most a $32^d z$ fraction of each
set so every surviving entry can be joined to every surviving exit by
such a path. In one dimension take the first and last $\lfloor N/3\rfloor$
positions. Each loses at most a $4z$ fraction and the undeleted
middle positions suffice.

In higher dimensions take the oriented lower-dimensional entry sets
in the first $\lfloor N/4\rfloor$ slices and the oriented exit sets
in the last $\lfloor N/4\rfloor$. Reversal exchanges the two sets.
If a slice has deletion fraction $z_i>\epsilon_{d-1}$, discard it.
There are at most $N/32$ such slices. In each slice the fraction lost
from either prescribed set is at most $4\cdot32^{d-1}z_i$, also
covering discarded slices. Summing over a quarter gives at most
$4\cdot32^{d-1}Nz/\lfloor N/4\rfloor\le32^dz$.
In the middle there remain at least $N/4-2-N/32$ intact pairs of
usable slices. From each choose the mark opposite to the preceding
slice, beginning with the requested entry slice. Drop the last
intermediate slice if needed to alternate with the requested exit.
At least $N/8$ intermediate slices remain. Across every transition
the oriented exit and next entry use the same prescribed lower-dimensional
set. Each retains at least three quarters of it, so choose a common
point and use the first-coordinate arc. Applying induction in each
slice gives the required length.
\end{proof}

Let $G=(\Z/Q\Z)^{h+1}$. A step in $\A$ uses each digit
$0,\ldots,b-1$ exactly $b$ times in the first $h=b^2$ coordinates
and ends in zero or one. The balanced multinomial coefficient is
maximal, by moving a digit from a larger count to a count smaller
by at least two. Thus $2b^h/(h+1)^b\le q\le2b^h$.
For $k=2$ or $2R$, if $s_1+\cdots+s_k=ks$ in $G$ and all terms lie
in $\A$, then every $s_j=s$. No coordinate sum wraps modulo $Q$.
The first $h$ entries have equal squared norm, so summing squared
distances to their average gives zero. An average at either binary
endpoint also forces equality. This is a balanced-digit variant of
the convexity method of Behrend~\cite{Behrend}. Multiplication by
$k$ is injective on $\A$ and these properties pass to products.
Permuting the first $h$ coordinates and optionally reflecting the last
by $x\mapsto1-x$ gives a transitive affine action on $\A$.

Order $G$ lexicographically by residue representatives, marking the
parity of the last coordinate. Each consecutive pair in the natural
pairing has opposite marks, as does each pair in a translate of $\A$
with common first $h$ coordinates, even across wraparound. Use the
reflected order on $G^d$. Its restriction to a product of translates
is the corresponding reflected order. Both $P$ and $q$ exceed the
lemma's threshold for large $b$.

\subsection{Local requests and propagation}\label{sec:locals}
Rows and physical columns are indexed by $i,j\in G^d$.
Cell $(i,j)$ is active when $j=i+s$, $s\in\A^d$.
There are $M=P^d$ rows with $q^d$ active cells each. A role specifies
a particular path in the rules below, including its starting root,
choice of entrance and axis. A row role supplies one label per row,
a cell role one per active cell. All roles have an axis $a$, defaulting
to one when unspecified. Write $\pi_a$ for deletion of the $a$th
$G$ coordinate. Paths ending at equality sinks are the four requests
of Appendix~\ref{app:weak}.

\paragraph{Row roles.}
Give row $i$ roots $A_i,B_i,C_i$ and private vertices $o_i,l_i,r_i,z_i$.
All three roots reach the first three vertices directly, and $B_i,C_i$
have arcs to $z_i$. Add both directions between $o_i,l_i$.
Request $A_io_il_i,C_il_io_i$ and $U_i(z_i)=U_i(o_i)$,
where $X,Y,U$ are the distance differences from Section~\ref{sec:strict}.
These are six labels. Define
\[
 L_i=Y_i(l_i)-Y_i(o_i),\qquad H_i=Y_i(r_i)-Y_i(o_i).
\]
The first two requests imply $L_i=w_{o_il_i}+w_{l_io_i}\ge2$.

Each coordinate line of rows parallel to axis $a$ receives its own
outer roots $A',B',C'$ and reference vertices $b',Z'$. All three
roots reach $b'$ and every $o_i,l_i,r_i$ on this line directly.
Only $B',C'$ have direct arcs to $Z'$, which has arcs to every $r_i$
on the line. For each row and each incident line use six private
equality sinks. In the notation $f[u,v]$ meaning $f(u)=f(v)$, require
\[
\begin{array}{lll}
\Delta_{A_i A'}[o_i,l_i], & \Delta_{C_i C'}[o_i,l_i],
    &U'[Z',o_i],\\
\Delta_{A_i A'}[o_i,r_i], & \Delta_{C_i B'}[o_i,r_i],
    &Y'[b',o_i].
\end{array}
\]
Thus $Y'(l_i)-Y'(o_i)=L_i$ and $X'(r_i)-X'(o_i)=H_i$.
Rows satisfying these conditions on a line have common baseline
$X',Y',U'$ at their $o_i$.

\paragraph{Cell roles.}
Each physical column has $O_j,V_j,E_j,F_j,G_j$. Row roots have arcs
to all five vertices of each active column in that row and to no
other columns. Add $z_iG_j$ for each active cell. Use the seven
equalities \eqref{eq:seven} and $X_i[O_j,o_i],Y_i[O_j,o_i]$.
At a lower sink request $A_i$ via $l_i$ and $C_i$ via $V_j$. At an
upper sink request $C_i$ via $r_i$ and $A_i$ via $V_j$.
Comparing against the exchanged entrances gives
\begin{equation}\label{eq:input}
 L_i\le x_{ij}:=Y_i(V_j)-Y_i(o_i)\le H_i,\qquad
 X_i(G_j)=X_i(o_i)+2x_{ij}.
\end{equation}
These are $9\cdot4+4=40$ labels. For each of these eleven sink types
share a sink by the key
\begin{equation}\label{eq:key}
 (\text{type},\ \pi_a(2j-i),\ i_a,\ s_a).
\end{equation}
Two active cells sharing a key in the same row coincide by injectivity
of doubling on the projected steps. Two sharing a column also coincide.
Thus different cells at the sink have distinct signal and private
vertices. We check reachability of unwanted entrances below.

\paragraph{Propagation in both arrays.}
On each coordinate line of physical columns, for each ordered $u<v$
in reflected order make a crossing $P_{uv}$. Starting at $G_u$, visit
all $P_{uv}$ in increasing $v$. Starting at $V_v$, visit all $P_{uv}$
in increasing $u$. These chains have distinct fresh ends even if empty.
For each active cell and axis, two paths to $G_j$, directly from $A_i$
and via $z_i$ from $B_i$, continue along its full chain.
Two more paths directly to $V_j$ from $A_i,C_i$ follow its full chain.
Each goes from the end to a sink keyed by \eqref{eq:key}, using a
separate type for each of these four roles on this axis. Include
each required arc only once. For active $u<v$ with both groups hit,
tight prefixes imply
\[
 X_i(P_{uv})=X_i(G_u),\qquad Y_i(P_{uv})=Y_i(V_v),\qquad
 U_i(P_{uv})\ge U_i(z_i).
\]
The inequality uses the tight $B_i$ suffix from $z_i$ as an available
route for $C_i$. Equations \eqref{eq:input} and $U_i(z_i)=U_i(o_i)$
therefore give $x_{iv}\ge2x_{iu}$.

For each row line repeat this construction in a separate graph with
$(G_u,V_v,z_i)$ replaced by $(r_u,l_v,Z')$ and roots by the outer
roots. Stop the four requests at their chain ends. At an intersection,
$Y'(l_v)-X'(r_u)\ge U'(Z')$ gives $L_v\ge H_u$ for two complete
rows on the line. No chain returns to any signal vertex. These rules
give $H=6+(24+4)d$ row roles and $L=40+4d$ cell roles.

\paragraph{Loss at one position.}
Choose a role uniformly, then a row uniformly, then an active cell
uniformly for a cell role. Thus an individual row label has mass
$1/((H+L)P^d)$ and a cell label $1/((H+L)P^dq^d)$.
If the failed labels have mass at most $\eta=\epsilon_d^2/(H+L)$,
at most $\epsilon_d P^d$ rows have any failed row label or more than
$\epsilon_d q^d$ failed cell labels. In each other row at most
$\epsilon_d q^d$ active cells are incomplete. Lemma~\ref{lem:reflected}
gives $H_i\ge2^{c_dq^d-1}L_i$ in each such row. A second application
gives a path of at least $c_dP^d$ good rows. The last output is at
least $2^{b_*+1}$ for $b_*$ in Table~\ref{tab:params}. Its two
positive distance terms are bounded by direct arc costs, so peak
below $2^{b_*}$ forces failure mass greater than $\eta$.

\subsection{Realizing the local graph}\label{sec:localprices}
Index rows and physical columns from zero in their respective orders,
with ranks $\rho_i,\theta_j$. Set
\[
 x_{ij}=2^{\rho_i M+\theta_j+1},\qquad
 L_i=2^{\rho_i M+1},\qquad H_i=2^{(\rho_i+1)M},\qquad K=2^{M^2+8}.
\]
Values at inactive cells are used only to certify inequalities.
For each existing direct arc use the following three-root costs,
listed as $(a,a-X,a-Y)$.
\[
\begin{array}{c|rrrrrrrr}
 &O_j&V_j&E_j&F_j&G_j&o_i&l_i&r_i\\ \hline
a&K&K&K&K&K&K&K+1&K\\
X&0&0&x_{ij}&x_{ij}&2x_{ij}&0&0&0\\
Y&0&x_{ij}&x_{ij}&2x_{ij}&2x_{ij}&0&L_i&H_i
\end{array}
\]
For outer roots take the same private costs except for $r_i$ with
costs $(K,K-H_i,K-H_i)$ and $b'$ with all costs $K$.
The arcs into $z_i,Z'$ cost $K/2$. Give $o_il_i,l_io_i$ costs
$1,L_i-1$, and $z_iG_j,Z'r_i$ costs $K/2-2x_{ij},K/2-H_i$.
The two-cycle ties the indicated paths, and the detours via $z_i,Z'$
tie the corresponding direct arcs. All costs are positive.
At each equality sink complete the first root's distance to $3K$.
At lower and upper sinks complete respectively the $C_i$ and $A_i$
distance to $3K$. The other root's choice follows from $L_i\le x_{ij}
\le H_i$.

For inner crossings put $e=4+\theta_u+\theta_v$ and assign the
potential triple
\[
 (K+e,\ K+e-2x_{iu},\ K+e-x_{iv}).
\]
Charge each chain arc the increase in $e$, using $e$ on the first arc.
Moving along a $G$ chain leaves $u$ fixed and increases $v$, so $A_i,B_i$
are tight and the $C_i$ increase is smaller. On a $V$ chain $A_i,C_i$
are tight and the $B_i$ increase is smaller. The initial inequalities
use $x_{iv}\ge2x_{iu}$ and $X_i(V_v)=0$. This remains a valid lower
bound on crossings reached by switching chains, including inactive
indices. For outer crossings use $e=4+\rho_u+\rho_v$ and the triple
$(K+e,K+e-H_u,K+e-L_v)$, subtracting one from the first arc out of
$l_v$. The same inequalities follow from $H_u\le L_v$ and monotonicity.
Charge one on all terminal extensions. An outer root can enter another
axis's graph via a private vertex, but no chain can return to its
original axis. Sinks cannot serve as transit vertices.

\paragraph{Projected endpoints.}
For a cell role fix $a,i_a,s_a$. The entry is its specified root
at projected position $\pi_a(i)$, the exit its sink at
$\pi_a(2j-i)$. Positions determine physical terminals within the role
and these fixed coordinates. Every path from an allowed entry to an
allowed exit changes position by two steps of $\A^{d-1}$. Indeed, if
it uses the exit arc for $(i',j')$ via a private vertex then $i=i'$,
and its displacement is twice $\pi_a(j'-i')$. Otherwise its first
signal column $j_0$ is active for $i$, possibly reached through $z_i$.
All chain switches are along axis $a$, so $\pi_a(j_0)=\pi_a(j')$.
The displacement is
\[
 \pi_a(j_0-i)+\pi_a(j'-i').
\]
For the requested exit the two steps have average $\pi_a(s)$ and
must coincide with it. Hence $\pi_a(j')=\pi_a(j)$ and
$\pi_a(i')=\pi_a(i)$. The fixed hidden coordinates give
$(i',j')=(i,j)$. In the private case use injectivity of doubling.
Thus the only available entrances come from that cell. A chain may
start at a different value on the hidden axis, already covered by the
potentials above.

For each row label add a private single-incoming terminal. In a fixed
row role with fixed hidden $i_a$, its root can reach such a terminal
only at its own projected position. Inner roots reach only their own
private row vertices, and outer roots see only their own line on the
designated axis. The reference sink for that line is private to the
given equality. Chains on other axes cannot return. To allow two steps
also in these roles, for each role and $i_a$ add two successive layers
indexed by $G^{d-1}$. From the private terminal and then from the first
layer allow every step in $\A^{d-1}$ at unit cost. The second layer
serves as exit. Request two copies of the prescribed step. The average
property forces the same intermediate position for its endpoints.
These extensions cannot return to the local array, and a failed
original row label makes every corresponding extension fail.

\subsection{Concatenating the requests}\label{sec:concat}
At each layer $x=0,\ldots,R-1$ make $2RS$ positions indexed by
height, each holding a fresh local graph. The $F=RS^2$ lines have
heights $c+\lambda x$ for $1\le c\le RS$, $1\le\lambda\le S$.
At most $S$ lines visit a position, and an adjacent pair of positions
identifies its line. Each line has $J=P^{d-1}q^{d-1}$ tracks
$(\alpha,\sigma)\in G^{d-1}\times\A^{d-1}$, with base entries
$u_x=\alpha+2x\sigma$ and exits $u_{x+1}$.

Independently for each line and layer, choose a uniform role and a
uniform hidden row coordinate, and for cell roles a uniform hidden
step. Choose a uniform product affine action $z\mapsto D_x z+b_x$ on
the projected steps and an independent uniform translation $p_x$ of
$G^{d-1}$. Share all these choices among the line's tracks at that
layer. Their actual entry, step and exit are respectively
\[
 D_xu_x+p_x,\qquad D_x\sigma+b_x,\qquad D_xu_{x+1}+p_x+2b_x .
\]
The entry determines the root and row. The step specifies the cell
or the row suffix. Connect each exit to the next actual entry with one
bridge, taking the union of required arcs. Within a line an actual
exit recovers the next base entry by subtracting $p_x+2b_x$ and applying
$D_x^{-1}$. Hence repeated bridges are identical. Distinct lines
cannot share adjacent positions.

Each track requests the complete concatenated simple path. Its initial
and final heights recover the line since $R\ge2$. Its physical terminals
then recover $\alpha$ and $u_R$. Their difference $2R\sigma$ identifies
$\sigma$. This proves ordered-pair distinctness.

Give all local graphs the prescribed realization. Let $C_0$ bound the
cost of any designated local segment, for example the largest local
arc cost times the local vertex count. Charge a bridge of slope
$\lambda$ the cost $(RC_0+1)(1+\lambda^2)$. Every competitor uses
$R-1$ bridges with the same total slope. Nonconstant slopes increase
the sum of squares by at least one, costing more than all the designated
local segments together. Constant slopes force the same line. Thus
the competitor uses allowed terminals for that line's role at each
layer. By the projected endpoint property its displacement there is
$s_{x1}+s_{x2}$ with $s_{xj}\in\A^{d-1}$. Undo the affine changes at
each entry and exit. Bridges identify consecutive base positions, so
\[
 \sum_{x=0}^{R-1}\sum_{j=1}^2 D_x^{-1}(s_{xj}-b_x)=2R\sigma .
\]
Each summand is an allowed step. All must equal $\sigma$. Hence all
actual endpoints are those of the designated local routes, each of
which is shortest. This proves feasibility of every request together.

\subsection{Simultaneous control of all local loss sets}\label{sec:sampling}
For any fixed track the independent translation makes the actual
entry uniform conditionally on the affine action. Transitivity makes
the actual step uniform, independently of the entry. Restoring the
hidden coordinates gives exactly the local distribution $p_j$ above.
At a given line and layer, any single row label can occur on at most
$q^{d-1}$ tracks since the entry fixes $\alpha$ once $\sigma$ is
known. A cell label occurs at most once. If $\Delta_j$ denotes these
bounds, then $D_0=\max_j\Delta_j/p_j\le WJ$ with
$W=(H+L)Pq$. We use this upper bound even if some columns are empty.

Choose integer $S$ satisfying
\begin{equation}\label{eq:sampling}
 S\ge16(W/\tau)^2\ln(8R^3SM_{\rm lab}).
\end{equation}
With $B_0=16(W/\tau)^2$ and $C=8R^3M_{\rm lab}$, the ceiling of
$4B_0\ln(4B_0C)$ works. Indeed $\ln(CS)\le\ln(4B_0C)+
\ln(2\ln(4B_0C))\le3\ln(4B_0C)$.

Let $Q_{fx}$ be the $J$ by $M_{\rm lab}$ incidence matrix of the
chosen labels on line $f$ at layer $x$, one unit per row.
Its columns are orthogonal. With $D=\operatorname{diag}(p)$,
$\norm{Q_{fx}D^{-1/2}}_2\le\sqrt{WJ}$.
Fix layers $x<y$. Sum over lines the matrices
\[
 A_f=D^{-1/2}Q_{fx}^{\mathsf T}Q_{fy}D^{-1/2}
\]
embedded in the block of their two actual positions, indexed at each
layer by position and label. Write $A=\sum_f A_f$.
The nonzero expectation block is $J\sqrt p\,\sqrt p^{\mathsf T}$
by independence between layers, taking expectations one track at a
time. The centered summands are independent across lines and bounded
in operator norm by $2WJ$. Both matrix variance sums have norm at most
$S(WJ)^2$, since each uncentered square product lives on one position
block with at most $S$ contributing lines, and centering only decreases
its expected square product.

Apply the self-adjoint dilation with off-diagonal blocks $X,X^{\mathsf T}$
to each centered summand $X$. Matrix Bernstein
\cite[Theorem 1.4]{Tropp} at $t=\tau SJ/2$ gives
\[
 \Pr\{\norm{A-\E A}_2\ge t\}
 \le 4RSM_{\rm lab}
   \exp\left(-\frac{t^2}{2(S(WJ)^2+2WJt/3)}\right)
 \le4RSM_{\rm lab}\exp\left(-\frac{\tau^2 S}{12W^2}\right).
\]
By \eqref{eq:sampling} the union over fewer than $R^2/2$ pairs has
probability less than one. Fix tables meeting all these bounds.

Now choose any bad labels of mass $\mu_v\ge\eta$ at every position
$v$, even after seeing the tables. Center their indicators by $\mu_v$.
A vector of centered values multiplied by $D^{1/2}$ in each position
has norm at most $\sqrt{2RS}$ on a layer and annihilates its expectation
blocks. Testing the matrix bound gives
\[
 \left|\sum_z U_x(z)U_y(z)\right|\le2RS\,t=\tau FJ ,
\]
where $U_x(z)$ is the centered value on global track $z$.
Thus $\sum_z(\sum_x U_x(z))^2\le RT+R(R-1)\tau T$, $T=FJ$.
Each track avoiding every bad label contributes at least $R^2\eta^2$,
so the surviving fraction is at most
$1/(R\eta^2)+\tau/\eta^2<\delta$.
For a global price of peak below $2^{b_*}$ take the bad labels to be
those failing in the local subgraph. A cheaper local subpath makes
the entire route fail, since positive cycles can be deleted. The
uniform estimate therefore covers every possible such price.

\subsection{Counting vertices and removing the subsequence}
The local rows and columns use $12P^d$ vertices and outer line roots
and references use $5dP^{d-1}$. Inner and outer crossings together
use at most $dP^{d+1}$, and chain ends use $4dP^d$.
There are $(1+6d)P^d$ private equality sinks and at most
$(11+4d)P^d q$ shared sinks by \eqref{eq:key}. The row terminals
and two auxiliary layers cost $3HP^d$ more. In total at most
$256dP^{d+1}$ vertices suffice locally. No bridge needs a new vertex.
Both $R$ and $1/\tau$ are $2^{O_\delta(d)}$, and
$\log M_{\rm lab}=O(d\log P)$. Hence
$S\le2^{O_\delta(d)}P^4\log P$ suffices, and the $2R^2S$ positions
use at most $N_b=\lceil2^{C_\delta d}P^{d+5}\log P\rceil$ vertices
for a sufficiently large constant $C_\delta$.

From the digit counts,
\[
 \log P=(b^2+1)\log(8Rb),\qquad
 \log q\ge b^2\log b-b\log(b^2+1).
\]
Thus $\log(P/q)=O_\delta(b^2d)=O_\delta(\log P/d)$ for
$d=\lfloor\sqrt{\log b}\rfloor$. It follows that
\[
 \log b_*\ge d(\log P+\log q)-O(d)
 \ge2\log N_b-O_\delta(\log P),\qquad
 \log P=\Theta_\delta\left(\frac{\log N_b}{\sqrt{\log\log N_b}}\right).
\]
When $b$ increases by one, $d$ increases by at most one and $R$
grows by at most a constant factor by its displayed formula. Therefore
$\log P$ changes by $O_\delta(b^2+b\log b)$ and
$\log N_{b+1}-\log N_b=O_\delta(\log P)$.
For any sufficiently large $n$, take the largest $b$ with $N_b\le n$
and add isolated vertices. The loss is absorbed by the same error
term. This proves the first lower bound of Theorem~\ref{thm:fraction}.
Its upper bound follows directly from Theorem~\ref{thm:root}.
\section{A stronger bound near full retention}\label{app:near}

The following variant avoids repeated endpoint pairs even when a row
constraint is represented by many requests. It uses the crossing
inequalities of Appendix~\ref{app:fraction} with sparse forward
connections in place of all pairs on each axis.

\subsection{Surviving paths with few distinct step lengths}
\begin{lemma}\label{lem:steps}
On $0,\ldots,k-1$ there is a forward directed graph with
$O(\log^2(k+1))$ distinct positive step lengths such that deletion of
at most $k/48$ vertices leaves a path on at least $k/2$ vertices.
\end{lemma}
\begin{proof}
We use local expansion in the spirit of Erd\H{o}s, Graham and
Szemer\'edi~\cite{EGS}. For any two ordered disjoint intervals of
length $t$ separated by at most one unused position, demand an arc
between every choice of subsets of sizes at least $t/4$ in both.

At each power of two $g\le k$, partition into consecutive blocks of
length $g$, ignoring the incomplete last block. For any two full
blocks whose indices differ by $1,\ldots,128$ use the same family
of cyclic shifts between them. It suffices to take
$\lceil8192\ln(4g)\rceil$ independent uniform shifts. Indeed for each
nonconstant character of $\Z/g\Z$, the real and imaginary parts of its
values at the sampled shifts have mean zero and lie in $[-1,1]$.
For such a variable $X$, convexity gives
$\E e^{sX}\le\cosh s\le e^{s^2/2}$. Applying this at $s=1/32$ and
$-1/32$ bounds the probability of absolute sample mean at least
$1/32$ by $2\exp(-\lceil8192\ln(4g)\rceil/2048)$.
A union bound over both parts and all characters is less than one.
The shift average diagonalizes in the character basis and has norm
less than $1/16$ off constants. For two subsets of densities
$a,b\ge1/8$, their normalized incidence inner product through this
average is at least $ab-\sqrt{ab}/16>0$. Each shift for a given block
offset contributes at most two step lengths, accounting for wrap.
Summing over scales gives the claimed number. For $t\ge16$ choose
$t/32<g\le t/16$. Fewer than $2g$ boundary positions are lost in
each interval, so some full block there has selected density at least
$1/8$. The two selected blocks differ by at most 128 indices.
For $t<16$ use $g=1$.

After $s$ deletions mark as bad all points belonging to an interval
of deletion density greater than $1/8$. Greedily take disjoint such
intervals in decreasing length. The chosen intervals have total length
at most $8s$ and their threefold extensions cover every bad point.
From a good point at the left end of an interval of power-of-two
length at least half its positions remain reachable. Induct by doubling
from length $t$ to $2t$. The left half has $t/2$ reachable positions,
so fewer than $t/4$ undeleted right positions are unreachable by the
interval property. At most $t/4$ positions were deleted in total.
This proves the induction, also in reverse. For any length take the
largest power-of-two subinterval at that endpoint, obtaining a quarter.
Between any two good points split their inclusive interval into two
equal pieces with at most one middle point omitted. The interval property
links the forward and backward reachable sets. Joining good points in
order gives a simple path through at least $k-24s$ points.
\end{proof}

\subsection{An economical set of physical columns}
Take $L=2^b$, $k=L^b=2^{b^2}$, $P_0=2bL^2+1$ and write
$u=\sum_{r=0}^{b-1}d_rL^r$. Set
\[
 s(u)=P_0\sum_r d_r(2L)^r+\sum_r d_r^2 .
\]
This increasing map has range in $[0,k2^{O(b)}]$.
No nonconstant three-term progression is possible. The low squared-norm
term contributes absolute error below $P_0$ in a midpoint equation,
so the high part and the norm part separately satisfy the equation.
Addition in the high part has no carries in base $2L$ and strict
convexity forces the digit vectors equal.

Row $i$ has active columns $J_i=\{i+s(u):0\le u<k\}$, $0\le i<k$.
Share cell sinks within a type by $i+j$. For two distinct cells with
equal sum, the offset of either crossed cell is the average of the
two offsets, so neither crossed cell is active. For each arc $u\to v$
of Lemma~\ref{lem:steps} and row $i$ use a crossing for the physical
pair $(i+s(u),i+s(v))$, once per distinct pair. For fixed $v-u$ the
change of each digit is determined by this difference and the carry
pattern, with at most $2^b$ patterns. The difference of squared norms
has at most $P_0$ possibilities. Thus there are at most
$O(2^bP_0\log^2(k+1))=2^{O(b)}$ distinct column differences and at
most $k2^{O(b)}$ crossings. Outer crossings use the graph of
Lemma~\ref{lem:steps} itself on the rows.

\subsection{Keeping one request per ordered pair}
Use the inner roots, private vertices, signal columns and chains of
Section~\ref{sec:locals}, now with a single triple of outer roots for
all rows. Use the reference $Z'$ as before and $o_0$ in place of $b'$.
The baseline equality $Y'[o_0,o_i]$ is omitted at $i=0$.
There are at most $2+4+24+4=34$ row labels per row. The first two
labels enforce the cycle, four enforce $U_i[z_i,o_i]$, twenty-four
come from the six private equalities, and up to four are outer chains.
Only nonempty chains are needed.

At each active cell use twenty-eight labels for \eqref{eq:seven}.
To enforce the common origin, use one sink with entrances $O_j,o_i$,
requesting both entrances from each of $A_i,B_i,C_i$. These six paths
give both $X_i[O_j,o_i]$ and $Y_i[O_j,o_i]$ by subtraction.
Use the four lower and upper labels from \eqref{eq:input} and up to
four chain labels. This gives at most $28+6+4+4=42$ labels per cell.
Each of the ten sink types (seven equations, one origin and two bounds)
is shared by $i+j$. An inner root in a row of this group cannot reach
another cell's private vertices or signal columns in this group, by the
crossed-cell observation. Chains only lead to terminal extensions.

The following two operations enforce the endpoint condition.
\begin{enumerate}
\item For each of the 38 non-chain cell roles give each group sink
a separate one-arc terminal for that role. A row and sum $i+j$ determine
the cell. For each inner chain give its last vertex a separate terminal
for each of the two roles on it, indexed by physical column and chain
type. A row and a physical column determine the active cell. In both
cases append the arc to the label. Thus labels from the same inner
root in different cells or roles have different terminals.
\item Give every original row label its own private terminal with one
incoming arc from its old endpoint. Make $k$ fresh sources for each
of the six root types. For an inner type connect each such source to
all roots of that type, and for an outer type to its single outer root.
Replace each row label by $k$ requests, one per corresponding source,
using the prescribed root, old label and new terminal.
For an inner-root row label, all its old endpoints are private row
vertices or sinks fed only from that row's private vertices and $z_i$.
No other inner row can enter them. The equalities involving $Z'$ or
$o_0$ have only outer-root labels. Outer-chain labels also start at
the single outer root of their type. Thus the new source cannot gain
a shortcut through a different root.
\end{enumerate}
Charge each added arc one. Each new request contains its old label as
a subpath. For joint feasibility, use Section~\ref{sec:localprices}
with $M$ the number of distinct physical columns, $\rho_i=i$,
$\theta_j$ the increasing column rank, and $K=2^{kM+8}$.
Give the six-path origin sink both entrance costs $2K$ for that cell.
The same chain potentials work on a subsequence of crossings since
both indices increase in their respective orders, and a new first
crossing uses the same initial charge rule. The crossed-cell property
certifies all shared sinks. New endpoints do not permit transit.
Hence all requests are shortest together with distinct endpoint pairs.

\paragraph{Loss accounting.}
The total is at most $76k^2$ requests. If at most $k^2/48^2$ fail,
at most $\lfloor k/48\rfloor$ rows lose more than $k/48$ each.
In every other row all original row labels hold, since each failure
there loses $k$ requests. At most $\lfloor k/48\rfloor$ cells there
have an incomplete label set. With $a=\lceil k/2\rceil$,
Lemma~\ref{lem:steps} and the inner crossing inequalities imply
$H_i\ge2^{a-1}L_i$ in each such row. The outer graph gives a path
of $a$ surviving rows, so the last $H_i$ is at least $2^{1+a(a-1)}$.
The direct distances bound it by $2(B-1)$, yielding
$B\ge1+2^{a(a-1)}$.

There are $k2^{O(b)}$ possible sums $i+j$ and physical columns.
The role terminals need only a constant factor more vertices.
All private row terminals and prefix sources use $O(k)$ vertices,
although the prefix stars can have quadratically many arcs.
The total is at most $2^{b^2+Cb}$ for an absolute $C$.
Choosing the largest $b$ with this bound at most $n$ gives
$k\ge n2^{-O(\sqrt{\log n})}$. This proves the second assertion of
Theorem~\ref{thm:fraction}.

\paragraph{Finite check.}
On four small ordered graphs the endpoint construction gives respectively
$280$, $1{,}168$, $1{,}168$ and $4{,}768$ distinct ordered pairs.
The largest instance has $4{,}205$ nonisolated vertices and $6{,}060$
arcs. The accompanying checker recomputes all requested costs and
distances with integers. The asymptotic deletion estimate uses
Lemma~\ref{lem:steps} independently of these examples.
\section{An exact gap under a signed 64-bit ceiling}\label{app:tower}

Let $t_1,\ldots,t_L\ge2$ be integers, $T_0=1$,
$T_j=\prod_{i\le j}t_i$ and $T=T_L$. We construct a graph with one
directed two-cycle and $k$ weak requests, each having just one simple
competitor. Their comparison matrix $B$ has image lattice of index
$T$ in $\Z^k$. This yields both a score gap and indistinguishable
finite tests of a pricing function.

\paragraph{Oriented faces.}
Begin with directed digons $R_j$ on separate pairs $a_j,b_j$ with
edges $E_j=a_jb_j$ and $F_j=b_ja_j$. These are incidence data for
the graph. Start with a face of boundary $R_0$. In band $j$ let
$t=t_j$, $c=a_j$, $d=b_j$. Let $o_i$ alternate between $a_{j-1}$
and $b_{j-1}$ starting at the former and ending there at $i=2t$.
Use the oriented faces
\[
 (o_{i+1},o_i,c)\quad(0\le i<t),\qquad
 (o_{i+1},o_i,d)\quad(t\le i<2t),\qquad
 (o_t,c,d),\quad(o_0,d,c).
\]
Use the old boundary edge traversed backwards on each first side.
Distinguish spokes $U_i=o_ic$ for $0\le i\le t$ and $V_i=o_id$
for $t\le i\le2t$ even with repeated endpoints. Consecutive faces
of each fan share the corresponding spoke. The last two faces use
$U_t,E_j,V_t$ and $V_{2t},F_j,U_0$. Each spoke occurs twice in
opposite orientations, so the band boundary is $R_j-t_jR_{j-1}$.
Close with a face of boundary $-R_L$. The initial face forms group
zero, each band forms group $j$, and the closing face joins the last
group. Within band $j$ allow $s_j$ subdivisions, each replacing one
triangle by three consistently oriented triangles meeting at a fresh
interior vertex.

\paragraph{Incidence graph.}
Create one source per vertex, one middle vertex per edge and one sink
per face. Add arcs from sources to incident edges and from edges to
incident faces. At each face corner request the path from its vertex
through the departing edge to that face. The competitor uses the
entering edge. A face has distinct vertices and edges, so these
two possibilities exhaust the simple paths. Split the middle vertex
of $E_0$ into $X,Y$ with arcs in both directions. Connect $a_0$ to
$X$ and $b_0$ to $Y$. Exit via $Y$ to the initial face and via $X$
to incident first-band faces. A request using this edge must cross
the two-cycle once, and its competitor using this edge goes directly
through one split vertex. A second traversal repeats a vertex.

The incidence counts are
\begin{align*}
 N_0&=2+\sum_j(2+s_j),&
 N_1&=2+\sum_j(2t_j+4+3s_j),\\
 N_2&=2+\sum_j(2t_j+2+2s_j),&
 k&=4+6\sum_j(t_j+1+s_j).
\end{align*}
Thus $N_0-N_1+N_2=2$. With $N_0+N_1+N_2+1$ vertices and
$2N_1+k+2$ arcs the connected graph has cycle rank $k$.

\paragraph{The comparison lattice.}
Take in $B$ the requested path vector minus its competitor for each
corner. Every edge-to-face arc gives a difference of adjacent corner
units. A shared spoke at an endpoint gives a similar unit difference
between neighboring faces, by opposite orientations. Both fans are
connected through their seams, subdivisions preserve this connectivity
and the closing face attaches to the last band. These differences
therefore generate all integer vectors of sum zero within each group
by following a spanning tree. After summing coordinates per group,
let $e_j$ denote group units. Boundary incidence columns give
$\pm(e_{j-1}-t_j e_j)$ and the split arcs give $e_0,t_1e_1$.
All other columns project to zero. The last split column is redundant.
Eliminating $e_0,\ldots,e_{L-1}$ from $e_0=0$ and
$e_{j-1}=t_j e_j$ gives $\Z^k/B\Z^E\simeq\Z/T\Z$.
For corner $i$ of group $j$ set $\alpha_i=1/T_j$. Column cancellation
also gives
\[
 \alpha^{\mathsf T}B=\mathbf1_{XY}^{\mathsf T}
                    +\mathbf1_{YX}^{\mathsf T}.
\]
Here the two surviving arcs are the only directed cycle.
Given $x=Bw$, arc costs can be made positive by a potential exactly
when $\alpha^{\mathsf T}x>0$. Split the positive cycle sum evenly by
adjusting the potential at $Y$, then use large negative source and
large positive sink potentials. Full row rank supplies real preimages.
Thus the attainable nonnegative gap vectors $y_i=\max(0,x_i)$ under
cycle sum at least one are exactly
$\{y\ge0:\alpha^{\mathsf T}y\ge1\}$. Necessity follows by monotonicity
and sufficiency by taking $x=y$. Any single deletion restores
feasibility, while all requests together are impossible.

For a nonnegative price vector $a$ the minimum of $a^{\mathsf T}y$
under this normalization is $v(a)=\min_i a_i/\alpha_i$.
For any integer test bound $b\ge1$ use a common prefix of $s$ doubling
bands with $2^s\ge b$. Append $\ell$ bands with $(t_j,s_j)=(2,1)$
in one graph and $(3,0)$ in another. Group sizes agree. Any test in
$\{0,\ldots,b\}^k$ either has a zero entry or attains its minimum in the
common prefix including group zero. Thus all such tests agree. Pricing
one last-group corner at one and all others at $2^s3^\ell$ gives a
ratio $(3/2)^\ell$.

\paragraph{Integer optimum.}
Choose a closing corner $p$. If it alone fails, $2\le
\alpha^{\mathsf T}Bw\le(Bw)_p/T$. The two competing paths each have
two arcs, so the peak is at least $T+1$. Conversely the lattice
calculation gives integer $w$ with $Bw=2T e_p$, here using a corner
unit. The cycle sum is two. Put $\phi_X=0$ and $\phi_Y=1-w_{XY}$ to
make both cycle costs one, and use sufficiently large opposite integer
potentials at sources and sinks. This preserves $Bw$ and gives positive
weights.

Score $p$ at one and every other request at two. The unrestricted
optimum loses exactly one. If $T+1>2^{63}-1$, restricted weights
must lose at least two. Put cost two on $XY$ and zero elsewhere,
then add potential differences with values $-2$ on sources, $2$ on
sinks, $-1$ at $Y$ and zero elsewhere. All costs lie in $[1,3]$.
Only the initial corner using $XY$ fails, so the restricted loss is
exactly two. For $63$ doubling bands without subdivision the counts
are $1{,}015$ vertices, $2{,}152$ arcs, $1{,}138$ requests and total
score $2{,}275$. The two optima are $2{,}274$ and $2{,}273$.
\section{Large minors at small feasible weights}\label{app:minor}
\begin{theorem}\label{thm:minor}
Infinitely many planar DAGs with separate source and sink boundary
arcs admit a minor of the recovery rows \eqref{eq:row} of order
$\Theta(n)$ and magnitude $2^{\Omega(n\log n)}$. Their original
integer weights have polynomial peak. On planar DAGs without the
boundary condition the selected rows can even be simultaneously tight
and extend to an active basis at every vertex of the recovery LP.
\end{theorem}
The theorem concerns a subdeterminant. An active basis containing it
can have a much smaller determinant. We give the argument because
bounding every minor is a genuine limitation of the method of
Appendix~\ref{app:width}. Layered paths controlled by ranks also occur
in shortest-path discrepancy~\cite{discrepancy}. Here one permutation
must produce large total logarithmic volume across many frequencies.
Use natural logarithms throughout this appendix.

\subsection{A permutation matrix estimate}
For a permutation $\pi$ of $1,\ldots,q$ and a unit complex number $z$
put
\[
 F(t,d)=|\{j\le t:\pi(j)\le d\}|,\quad M_{td}=z^{F(t,d)},\quad
 Q_{td}=M_{t+1,d}-zM_{td}\qquad(0\le t,d<q),
\]
where $M$ also includes row $q$ and the count starts at $j=1$.
Ordering the rows of $Q$ by rank $\pi(t+1)$ gives a lower triangular
matrix with diagonal modulus $|1-z|$. Write
$Z_k(Q)=\sum_{|I|=|J|=k}|\det Q_{I,J}|^2$.
We will choose absolute even integers $b,P$ and, for
$q=Pb^h$, $k=b^h$, a distribution of $\pi$ independent of $z$ such
that for all $|(1+\bar z)/2|\le1/2$,
\begin{equation}\label{eq:phase}
 \E\ln Z_k(Q)\ge c\,hk\ln b
\end{equation}
with absolute $c>0$.

Write $\alpha=\bar z$. Swapping two adjacent operations originally in
increasing rank order sends their rows, still labeled by rank, from
$(U,V)$ to $(U,\alpha V+(1-\alpha)U)$. Substitution on columns
below both ranks, between them and above both gives this identity.
In an increasing group of size $s$ with rows $B_i$, move selected
positions $F$ to the end, preserving order in each part. Set
$R_i(x)=\alpha x+(1-\alpha)B_i$. A selected row stays $Y_j=B_j$.
For $j$ unselected and $F\cap[1,j-1]=\{i_1<\cdots<i_l\}$, its new
row is
\[
 Y_j=R_{i_1}\circ\cdots\circ R_{i_l}(B_j),
\]
since it crosses the nearest selected operation first. Write
$C_i=B_i-B_{i-1}$ with $B_0=0$ within a group.

\begin{lemma}\label{lem:rotate}
Put $p_0=1/1728$, $\gamma=1/4000$, $\epsilon=\gamma/1000$.
For sufficiently large fixed $b$ and $b/4\le s\le b$ put
$L=\lfloor\epsilon s\rfloor$, $D=s-L$. Select each of the first
$D$ positions independently with probability $1/2$ and no others.
For any nonzero list of complex scalars $B_i$, in the phase range
of \eqref{eq:phase},
\[
 \E\ln\sum_i|Y_i|^2\ge\ln\sum_i\lambda_i|C_i|^2,\qquad
 \lambda_i=\begin{cases} b^\gamma&i\le D,\\ b^{-3}&i>D.\end{cases}
\]
For $s<b/4$ the same holds without reordering and with $\lambda_i=1/4$.
\end{lemma}
\begin{proof}
For independent fair bits $\nu_i$ define $X_0=1$,
$X_i=\alpha^{\nu_1+\cdots+\nu_i}$, $\rho=(1+\alpha)/2$.
If $S_a=\sum_{i=0}^l a_iX_i$ and $V=\sum_i|a_i|^2$, then
\begin{equation}\label{eq:mom}
 V/3\le\E|S_a|^2\le4V,\qquad \E|S_a|^4\le48V^2 .
\end{equation}
Indeed $e_0=1$, $e_i=X_i-\rho X_{i-1}$ for $i>0$ are orthogonal.
Conditionally on earlier bits each $e_i$ for $i>0$ is symmetric
with modulus $\sqrt{1-|\rho|^2}$. With
$d_i=\sum_{j=i}^l a_j\rho^{j-i}$ we have $S_a=\sum_i d_ie_i$.
Since $a_i=d_i-\rho d_{i+1}$ and $|\rho|\le1/2$,
$2\sqrt V/3\le\norm d_2\le2\sqrt V$. This proves the second moment
bounds. For a partial sum $A$, conditional addition of $d_ie_i$ has
fourth moment at most $|A|^4+6|A|^2|d_i|^2+|d_i|^4$. Induction gives
$3\norm d_2^4$ and proves \eqref{eq:mom}.

Let $G=\sum_{i\le D}|C_i|^2$ and $S=\sum_i|Y_i|^2$. For $j>D$,
\[
 Y_j=B_1+\sum_{i=1}^{D-1}X_i(B_{i+1}-B_i)+X_D(B_j-B_D).
\]
For $U=\sum_{j>D}|Y_j|^2$, put $V_j=G+|B_j-B_D|^2$.
Equation~\eqref{eq:mom} and Cauchy--Schwarz give
$\E U\ge\sum V_j/3$, $\E U^2\le48(\sum V_j)^2$.
Discarding the part below half the mean and using Cauchy--Schwarz
again gives $\Pr(U\ge LG/6)\ge p_0$ if $G>0$.

To bound the negative logarithmic tail, normalize
$\sum_{i\le D}|B_i|^2=1$ when it is positive. For $0<t\le1/64$ set
$K=\lceil\log_2(1/t)\rceil$. Call a prefix entry large if
$|B_i|^2>t$. If there are at least $K$ large entries, all must avoid
selection for $S<t$, an event of probability at most $t$.
Otherwise let $a$ be the remaining small entries' total squared mass.
If $a\ge\sqrt t$ their selected mass has mean $a/2$ and variance at
most $ta/4$, so Chebyshev bounds the failure probability by
$4t/a\le4\sqrt t$. If $a<\sqrt t$ some large $j$ has
$|B_j|^2\ge1/(2K)$. Condition on all large entries being unselected.
The earlier small bits stay independent and fair. In $Y_j$ the term
from $B_j$ retains its modulus. The remainder is the earlier small
entries' random composition applied to zero. Their consecutive
differences including zero endpoints have squared sum at most $4a$,
so \eqref{eq:mom} bounds its second moment by $16a$.
As $8Kt\le1$, $S<t$ requires remainder at least $|B_j|/2$ in modulus,
of probability at most $128K\sqrt t$ by Markov.
Therefore $\Pr(S<t)\le(5+128K)\sqrt t$. Integrating at $t=e^{-x}$
gives $\E(\ln(1/S))_+\le C_0$ for an absolute $C_0$.

Undo normalization. Since $G\le4\sum_{i\le D}|B_i|^2$, we obtain
\[
 \E\ln S\ge\ln G+p_0\ln(L/6)-C_0-\ln4\ge\ln(2b^\gamma G)
\]
for sufficiently large $b$ when $G>0$. Inverting the affine
composition gives $|B_j|\le |Y_j|+2\sum_{i\in F}|Y_i|$.
Consequently $\sum|C_i|^2\le4\sum|B_i|^2\le40b^2 S$.
Thus $S\ge2b^{-3}\sum_{i>D}|C_i|^2$ for large $b$.
The maximum of the two lower bounds for $\exp(\E\ln S)$ exceeds
their average, also when $G=0$. Small groups follow directly from
the first norm inequality.
\end{proof}

\subsection{Recursion with randomly shifted groups}
Take $P\ge64b/\gamma$ even. At $h=0$ use the identity permutation.
Then $|Q_{00}|^2=|1-z|^2\ge3$. For the next level independently
sample $b$ child permutations of length $p=Pb^{h-1}$ on successive
disjoint rank intervals. In each child $j$ shift the operation indices
$t=0,\ldots,p-1$ by an independent uniform integer
$\delta_j\in[-p/2,p/2]$. Process groups $g=t+\delta_j$ in increasing
order, including outlying groups. A group has at most one row of
each child. Order it by child index, then apply Lemma~\ref{lem:rotate}
independently. Child orders persist, and a group's internal order
does not change any later group's initial counts.

Let $B$ denote the rows before internal reordering, $Y$ the actual
rows, and $W$ the rows $\sqrt{\lambda_i}C_i$ formed within each group.
On the block of columns of its child, a $B$ row equals its original
child row times a unit scalar. Earlier smaller blocks contribute a
constant prefix count and larger blocks contribute zero. The row
vanishes on all larger column blocks, since the current operation
multiplies $M$ there by $z$. Subtracting the previous row of that group
preserves both properties, since it belongs to a smaller block.

For an occupancy vector $\mathbf a$ selecting $a_g$ rows per group
with total $k$, let $Z_{\mathbf a}$ be the corresponding sum of squared
minors over all column choices. Set $R(\mathbf a)=\sum_{a_g\ge2}a_g$.
Condition on child permutations and shifts. Then
\begin{equation}\label{eq:occ}
 \E_F\ln Z_k(Y)\ge
   \ln\sum_{\mathbf a} b^{-4R(\mathbf a)}Z_{\mathbf a}(W).
\end{equation}
To prove it, replace one group at a time. If one row is selected,
fixing outside rows and columns makes the determinant a linear
functional on that row, so Lemma~\ref{lem:rotate} applies to its
list of values. Identically zero lists stay zero. If $a\ge2$ rows
are selected, the inverse bound in the lemma shows that the linear
map from $Y$ to $W$ within this group has norm at most $b^2$.
Its $a$th exterior power has norm at most $b^{2a}$ by singular value
decomposition. By multilinearity the determinant list transforms by
this exterior power, losing at most a factor $b^{4a}$ in squared sum.
Combine exterior choices and later occupancies using
$\E\ln\sum_i X_i\ge\ln\sum_i\exp(\E\ln X_i)$ for positive terms,
by convexity of log-sum-exp. This proves \eqref{eq:occ}. The group
changes are invertible, so each feasible occupancy has positive total.

In every child independently choose a $k'=p/P$ minor with probability
proportional to squared magnitude. Let $I_j$ be the chosen rows,
and let $T$ denote these minor choices. The corresponding parent minor
of $W$ is block lower triangular after reordering. Its squared magnitude
equals the product of the child squared magnitudes times
$\prod_j\prod_{t\in I_j}\lambda_{jt}$. The child choices are recoverable
from the parent row and column sets. Keeping only these terms of
\eqref{eq:occ}, then using $\ln\E e^X\ge\E X$, gives
\[
 \E_F\ln Z_k(Y)\ge\sum_j\ln Z_{k'}(Q_j)+
 \E_T\left[\sum_j\sum_{t\in I_j}\ln\lambda_{jt}
               -4R(\mathbf a(T))\ln b\right].
\]
For fixed $T$ two selected rows from different children collide in
one group with probability at most $1/(p+1)$. Therefore
$\E_\delta R\le k(b-1)k'/(p+1)\le kb/P$.

For a selected row of child $j$, its group $g$ belongs to $[0,p-1]$
with probability at least $1/2$. Conditional on $g$, other children
are present independently with the same probability
$u=\Pr(0\le g-\delta_l<p)$, at least $1/2$ on this interval.
Suppose $b-j\ge4\epsilon b$. If $u\ge1/8$, then except with probability
$O_\epsilon(1/b)$, the group size is at most $2bu$ and at least
$2\epsilon bu$ larger children are present. Indeed their respective
counts excluding the chosen child have means $(b-1)u,(b-j)u$ and
variances at most $b$, so Chebyshev gives both bounds. The selected row
therefore avoids the last $\lfloor\epsilon s\rfloor$ entries. If
$u<1/8$, the probability of group size $s\ge b/4$ is $O(1/b)$, also
by Chebyshev. When $g$ is in $[0,p-1]$, the probability that
$s<b/4$ is $O(1/b)$. Thus for all sufficiently large fixed $b$,
\[
 \E_\delta\ln\lambda_{jt}
 \ge(\gamma/2)\ln b-\ln4-O_\epsilon((\ln b)/b)
 \ge(\gamma/3)\ln b .
\]
The remaining at most $4\epsilon b+1$ children have log weights at least
$-3\ln b$. Since each contributes $k'$ rows, the expected log-weight
sum is at least $(\gamma/4)k\ln b$. With $4b/P\le\gamma/16$ we gain
at least $(\gamma/8)k\ln b$ per level. Induction proves
\eqref{eq:phase}. The choices of $b,P$ and the entire distribution
work for all stated phases at once.

\subsection{From frequencies to actual recovery rows}
Use a strip of $q+1$ levels $0\le t\le q$ of $2q$ positions each,
$0\le y<2q$. Split every position into in and out vertices linked by
a unit arc. From an out vertex at level $t$ move to the next level
at the same position for one unit, or one position right at cost
$1+\pi(t+1)$ when possible. This is a planar DAG with sources and
sinks on opposite boundary arcs. For $0\le x,d<q$ the unique cheapest
path from the first input at position $x$ to the last output at $x+d$
moves right in the $d$ cheapest layers. Thus at time $t$ it visits
$x+F(t,d)$ without crossing the strip boundary.

Let $A$ have these paths as columns and internal arcs as rows. Sum
rows at $y$ and $y+q$ in each level to obtain $\widehat M$.
From the row at $(t+1,y)$ subtract that at $(t,y-1\bmod q)$, obtaining
a square $q^2$ by $q^2$ integer matrix $\widehat Q$. Only this row
operation uses modular positions. On a Fourier vector $q^{-1/2}z^{-x}$
for $z^q=1$, a right shift by $a$ multiplies the output by $z^a$.
Consequently the unitary Fourier bases across positions give the
direct sum of the $Q_\pi(z)$ above. By Cauchy--Binet,
\[
 \ln\det(I+\widehat Q\widehat Q^{\mathsf T})
 =\sum_{z^q=1}\ln\left(1+\sum_{a=1}^q Z_a(Q_\pi(z))\right).
\]
At least $q/3-1$ phases in $[2\pi/3,4\pi/3]$ meet the hypothesis of
\eqref{eq:phase}. All other terms are nonnegative. Taking expectation
for one common permutation gives $\Omega(qhk\ln b)=\Omega(q^2\ln q)$
since $k=q/P$. Choose a permutation achieving this value.
The determinant on the left before taking its logarithm is a sum of
at most $4^{q^2}$ squared minors. Some minor has magnitude
$2^{\Omega(q^2\log q)}$. Each row is a signed sum of at most four
rows of $A$, so expansion costs at most another $4^{q^2}$ factor.
Hence $A$ has such a minor, necessarily of order $\Omega(q^2)$ by
Hadamard's bound for binary matrices.

\paragraph{One disk.}
Append sinks $v_y$ reached from last outputs $u_y$ at cost one and
from $u_{y-1}$ at cost $q+2$ when $y\ge1$. For $y=x+d$, $1\le d<q$,
the cost increase from displacement $d-1$ to $d$ is $d$, so the
winner at $v_y$ uses $u_y$. The row \eqref{eq:row} for $u_{y-1}v_y$
restricted to internal arcs is column $(x,d-1)$ minus $(x,d)$
of $A$, transposed.
Keep each $d=0$ column of $A$ and replace each other column by its
difference with its predecessor to form $A'$. Then $A=A'T$ with
$T$ block diagonal in $x$ and each block a prefix sum matrix.
All minors of $T$ are zero or signed units. Within each block the
prefix supports are nested, and consecutive differences on a restriction
are disjoint. Unbalanced row and column counts by block give zero.
Cauchy--Binet therefore transfers a large minor to $A'$ with loss
at most $2^{q^2}$. Expand away the at most $q$ first columns in this
minor, losing at most $q^{2q}$. Transposing and changing signs yields
the required recovery minor. Here $n=4q(q+1)+2q$.

\paragraph{Two disks.}
Take two copies of the original strip without extra sinks. Identify
only first-level inputs and last-level outputs on the boundaries of
two disks glued with opposite orientations. This embeds on the sphere.
Every arc has a private endpoint, and one disk cannot lead to the
other through an internal vertex since shared vertices are sources
or sinks. The result is a simple planar DAG on $8q(q+1)-4q$ vertices.
Give both copies identical original weights of peak $q+1$.
Order secondary powers of two so every second-disk arc has exponent
higher than every first-disk arc. The canonical path from a specified
source to the shared target then uses the first disk, while the prefix
to the tail of the last internal arc in the second disk is unique in
that disk. The recovery row for this last arc is tight and restricts on
second-disk internal arcs to the corresponding transposed column of
$A$. These rows thus contain its large minor directly.
All are constrained to equality in the profile system. At every vertex
of this nonempty pointed polyhedron, active rows span the column space
in the sense of full column rank. The selected rows are independent by
the nonzero minor and can be extended to an active basis. This proves
Theorem~\ref{thm:minor}.
\end{document}